%% file: JHEP-MeissnerEffect.tex
\documentclass[a4paper,11pt]{article}
\pdfoutput=1 
\usepackage{jheppub} 

\hypersetup{
  pdftitle={Holographic renormalization and bounds on magnetic response and screening (Version 16.9 Pro)},
  pdfsubject={Static response, renormalized photon kernels and screening bounds in probe superconductors},
  pdfkeywords={holographic renormalization, holographic superconductors, Meissner effect, London penetration depth, magnetic screening},
  colorlinks=true,
  linkcolor=blue,
  filecolor=magenta,
  urlcolor=blue,
  citecolor=blue,
}
\usepackage{amsthm}
\usepackage{array}
\usepackage{needspace}
\usepackage{placeins}
\usepackage{pgfplots}
\usepgfplotslibrary{fillbetween}
\pgfplotsset{compat=1.16}
\usepackage{lineno} 

\newtheorem{theorem}{Theorem}[section]

\title{Holographic renormalization and bounds on magnetic response and screening}

\author[a]{Lei Yin \footnote{Corresponding Author.}}
\emailAdd
{lei@scnu.edu.cn}
\affiliation[a]{School of Materials and New Energy, State Key Laboratory of Nuclear Physics and Technology, South China Normal University, Guangzhou 510006, China}
\author[b]{Donghao Sun , }
\affiliation[b]{State Key Laboratory of Nuclear Physics and Technology, Institute of Quantum Matter, South China Normal University, Guangzhou 510006, China}

\abstract{
How accurately does the London penetration depth describe magnetic screening
in a strongly coupled superconductor? We study the static transverse response
of probe holographic superconductors with a dynamical boundary photon.
In bulk dimension $D=4$ with a boundary Maxwell photon, the screening length exceeds both the
London depth and the longest static transverse current-correlation length
of the matter before gauging. Their quadrature sum bounds the screening
length from above. The leading photon pole is simple with positive residue.
The bulk share of the magnetic-gradient coefficient sharpens the upper
bound when the boundary Maxwell term is nonzero.
For all bulk dimensions $D\geq4$, we isolate the finite condensate
contribution to the matter susceptibility. Its condensate-free part is
ultraviolet finite in $D=4$, logarithmically divergent in $D=5$, and
power-divergent for $D>5$ before subtraction. Paired shifts of the finite
matter contact term and inverse photon coupling preserve the full kernel.
For a positive magnetic-gradient coefficient, replacing the stiffness
by its constant-profile value gives a lower bound on the London depth.
Replacing the gradient coefficient alone by its uncondensed value gives
an upper bound. For every bulk $D\geq4$, the stiffness and susceptibility
difference set the strength and spatial range of the added current response
and bound its energy cost at fixed vector potential and real momentum.
One numerical background illustrates both the screening and real-momentum bounds.
}


\begin{document}

\maketitle
\flushbottom


\input{section-1}
\input{section-2}
\input{section-3}
\input{section-4}
\FloatBarrier
\input{section-5}


\clearpage
\appendix
\addtocontents{toc}{\protect\setcounter{tocdepth}{1}}
\input{Appendix-A}
\input{Appendix-B}

\Needspace{8\baselineskip}
\bibliographystyle{JHEP}
\bibliography{MeissnerReferences}

\end{document}

%% file: section-1.tex

\section{Introduction}
\label{sec:introduction}

The Meissner effect is the defining electromagnetic property of a
superconductor, and the London penetration depth is its standard measure.
London theory obtains the depth from two numbers: the stiffness $\rho_s$,
which sets the transverse long-wavelength energy cost at fixed source and
phase sector, and the coefficient
$\kappa_m$ of the magnetic gradient energy, the inverse permeability.  Their
ratio gives $\lambda_{\mathrm L}^2=\kappa_m/\rho_s$. How accurately does this long-wavelength
estimate locate the pole that governs magnetic screening?

In high-$T_{\mathrm c}$ cuprates, superconductivity emerges from
strongly correlated electron matter \cite{Keimer:2015cuprates}. This
motivates tractable models of superconductivity at strong coupling.
Holographic superconductors provide such models
\cite{Gubser:2008px,Hartnoll:2008vx,Hartnoll:2008kx}. Their classical
bulk equations determine the static current response at finite
momentum, giving access to both the London depth and the spatial
decay of a magnetic field in the same strongly coupled condensate.

Screening requires a dynamical boundary photon, which boundary Maxwell terms
and mixed boundary conditions provide \cite{Witten:2003ya,Marolf:2006nd}.
This construction has been used to study vortices \cite{Domenech:2010nf},
plasmons and Coulomb screening \cite{Gran:2018plasmons,Mauri:2019screening},
and collective modes including the Anderson--Higgs mechanism
\cite{Ahn:2022azl,JeongEtAl:2023,AhnEtAl:2026DBI}.  Natsuume and Okamura used it
to establish holographic Meissner screening, including the bound-current
contribution to the permeability \cite{Natsuume:2022kic}.  Near the
transition, the local regime is described by Ginzburg--Landau theory
\cite{Yin:2015GL}.  In this paper we study a weak static transverse
perturbation of a homogeneous condensate at any temperature below
$T_{\mathrm c}$, rather than the nonlinear finite-field backgrounds of
Ref.~\cite{Pal:2020meissner}.

Two problems must be solved before these constructions yield a quantitative
statement about magnetic screening.  The first is the separation of matter
and photon.  The static transverse kernel combines the renormalized matter
response $\Pi_T^{\mathrm R}$ with the boundary Maxwell coupling $e_R$.
On the condensed solution $S$, the small-momentum expansions read
\begin{equation}
\Pi_T^{\mathrm R}(k)=-\rho_s+\chi_T^{\mathrm R}k^2+O(k^4),
\qquad
\mathcal K_T^{\mathrm R}(k)=\frac{k^2}{e_R^2}-\Pi_T^{\mathrm R}(k)
=\rho_s+\kappa_mk^2+O(k^4).
\label{eq:intro-response-kernels}
\end{equation}
Here $\Pi_T^{\mathrm R}$ is the current response per unit prescribed vector
potential, and its $k^2$ coefficient $\chi_T^{\mathrm R}$ is the matter
susceptibility. For $D\geq5$ the bare susceptibility diverges in the
ultraviolet. This includes $D=5$, which gives a $(3+1)$-dimensional boundary.
A finite Maxwell contact term shifts both $\chi_T^{\mathrm R}$ and
$e_R^{-2}$ by the same amount at fixed photon theory. The London depth
and the field produced by a current therefore depend on the full kernel,
with the photon coupling specified in the chosen subtraction convention.

The second problem is what the local expansion can tell us about the
response at finite momentum. A magnetic field that decays in space probes
the full kernel at imaginary momentum. The London approximation places
the leading photon pole at $k^2=-\rho_s/\kappa_m$, and we ask how far the
exact pole can lie from this estimate. A prescribed spatial modulation
probes the kernel at real momentum. Here we ask how much of the
long-wavelength stiffness survives when the potential varies over the
distance sampled by the condensate current.

To isolate the contribution of the condensate, we compare $S$ with the
uncondensed solution $N^\ast$ at the same temperature and, unless specified
otherwise, the same charge density (Section~\ref{subsec:bulk-background}).
We denote the full transverse photon kernel of Eq.~\eqref{eq:intro-response-kernels}
evaluated on these solutions by $\mathcal K_S(k)$ and $\mathcal K_{N^\ast}(k)$,
respectively. The common photon action and subtraction terms cancel
in their difference. For a prescribed transverse Fourier mode of
amplitude $\mathcal A$, condensation changes the quadratic field energy by
$\tfrac12[\mathcal K_S(k)-\mathcal K_{N^\ast}(k)]|\mathcal A|^2$.
The analysis yields four results.
\begin{enumerate}
\item \emph{Renormalized magnetic response.} We determine the static
response through $O(k^2)$ for all $D\geq4$. The condensate-free Maxwell
contribution to the photon gradient coefficient scales as $1/T$ in $D=4$
and as $T^{D-5}$ for $D>5$. In $D=5$ the full coefficient on the
uncondensed solution equals the inverse running coupling at $\pi T$ in
the chosen contact convention (Section~\ref{sec:renormalized-matter}).

\Needspace{9\baselineskip}
\item \emph{Stiffness and London depth.} Radial attenuation of the bulk
vector potential reduces the stiffness to $0<\rho_s<\rho_s^{\mathrm{cp}}$,
where $\rho_s^{\mathrm{cp}}$ is the value obtained with a constant radial
profile on the same condensate. Radial attenuation also lowers the
magnetic-gradient coefficient. For
$\lambda_{\mathrm L}^2=\kappa_{m,S}/\rho_s$, using only the constant-profile
stiffness gives a lower bound, and using only the condensate-free
gradient coefficient gives an upper bound. Using both estimates can
shift the London depth in either direction
(Sections~\ref{subsec:exact-stiffness} and \ref{subsec:london-bounds}).

\item \emph{Screening length and nonlocal correction.}  For a boundary Maxwell photon in bulk $D=4$,
let $\lambda_{\mathrm{scr}}$ be the exact magnetic screening length. It
is set by the pole of $1/\mathcal K_S(k)$ nearest $k=0$, at
$k^2=-\lambda_{\mathrm{scr}}^{-2}$, and governs the longest exponential
decay of the magnetic field when the source excites this pole. The pole
is simple and has positive residue. The screening length satisfies
\begin{equation}
\max\{\lambda_{\mathrm L},\ell_S\}<\lambda_{\mathrm{scr}}
\leq\sqrt{\lambda_{\mathrm L}^2+\ell_S^2},
\label{eq:intro-screening-bracket}
\end{equation}
where $\ell_S$ is the longest decay length of static transverse current
correlations in the condensed matter before gauging. Its thermal upper
bound is approximately $0.1601/T$. The fractional increase over the
London depth is bounded by
$\ell_S^2/(2\lambda_{\mathrm L}^2)$ and becomes small at weak photon
coupling with the matter background fixed (Section~\ref{subsec:screening-bracket}).
\item \emph{Finite wavelength.} For every bulk dimension $D\geq4$ and real
$k$, condensation increases the transverse photon kernel by
$\Delta\mathcal K(k)\equiv\mathcal K_S(k)-\mathcal K_{N^\ast}(k)$.
The increase lies between $\rho_s e^{-k^2\ell_{\mathrm{nl}}^2}$ and $\rho_s$,
where $\ell_{\mathrm{nl}}$ measures the spatial spread of the added current
response, $\ell_{\mathrm{nl}}^2=\Delta\chi_T^{\mathrm R}/\rho_s$, and
$\Delta\chi_T^{\mathrm R}\equiv\chi_{T,S}^{\mathrm R}-\chi_{T,N^\ast}^{\mathrm R}$.
These bounds quantify the added field energy at fixed vector potential
(Section~\ref{subsec:finite-momentum-envelope}).
\end{enumerate}

The covariant gauge-field counterterms and the mixed boundary conditions
for the photon are established in
Refs.~\cite{deHaro:2000vlm,Bianchi:2001kw,Skenderis:2002wp,Witten:2003ya,Marolf:2006nd,DeWolfe:2021duality}.
Here we separate the condensate, plasma and local contact contributions
through $O(k^2)$ in every bulk dimension $D\geq4$ and use their
temperature dependence to compare the two solutions at fixed photon theory.
The $D=5$ comparison must account for the ultraviolet instability of the
boundary photon \cite{Ishigaki:2026scheme}.

Earlier calculations established momentum analyticity of the transverse
matter response in the backreacted normal phase \cite{Yin:2016transverse}
and determined its low-temperature poles numerically \cite{Yin:2020static}.
A pole of the matter correlator gives the decay length of transverse
current correlations before gauging. Magnetic screening of the
dynamical photon comes from a zero of the full kernel. Our $D=4$ bound relates
these two lengths at finite condensate amplitude and controls the error
of the local London approximation. The proofs use properties of radial
boundary-value problems and positive functions of momentum
\cite{Kwasnicki:2018extension,Schilling:2012Bernstein}.

All results assume source-free standard quantization ($\nu>0$), the decoupled probe sector, and a rigid neutralizing
background charge.  The screening bracket of result 3 is proved for $D=4$,
where the kernel is finite.  In $D=5$ the running charge must be controlled
first, and this is the main open extension.

Section~\ref{sec:radial-problem} sets up the transverse radial problem.
Section~\ref{sec:renormalized-matter} constructs the renormalized photon
kernel, and Section~\ref{sec:exact-response-theorem} derives the bounds.
Appendices~\ref{app:variational-response} and \ref{app:renormalization}
give the supporting proofs, numerical checks and counterterm normalization.

%% file: section-2.tex

\section{Bulk model and the response at fixed boundary vector potential}
\label{sec:radial-problem}
\label{sec:holographic-formulation}

We compute the current induced by a prescribed boundary vector potential
by solving for its regular radial profile. Section~\ref{sec:renormalized-matter}
renormalizes that response and adds the dynamical boundary photon.
We use bulk dimension $D\geq4$, boundary spacetime dimension $d=D-1$,
and $n=D-2$ spatial dimensions. Tildes denote bulk fields and
calligraphic letters denote boundary Fourier amplitudes.

\subsection{Probe saddle and compensating background charge}
\label{subsec:bulk-background}

In the probe limit the charged matter obeys the Abelian--Higgs action
on a fixed black-brane geometry,
\begin{equation}
\begin{aligned}
S_{\mathrm M}
&=
\int\!\mathrm{d}^D x\,\sqrt{-g}
\left[
-\frac{1}{4g_F^2}\widetilde F_{MN}\widetilde F^{MN}
-\left(D_M\widetilde\Psi\right)^*
 D^M\widetilde\Psi
-m^2|\widetilde\Psi|^2
\right],
\\
D_M&=\nabla_M-\mathrm{i}q\widetilde A_M .
\end{aligned}
\label{eq:bulk-matter-action}
\end{equation}
Here $\widetilde F_{MN}=\partial_M\widetilde A_N-\partial_N\widetilde A_M$ is the
bulk field strength, and $g_F$, $q$ and $m$ are the bulk Maxwell coupling,
the charge and the mass of the scalar field.

The matter lives on a fixed Schwarzschild--AdS black brane with AdS radius
$L$.  With the radial coordinate $u=r_h/r$ and the scale $\alpha=r_h/L^2$,
the metric and the Hawking temperature are
\begin{equation}
\mathrm{d}s^2
=
\frac{L^2}{u^2}
\left[
\frac{\mathrm{d}u^2}{f(u)}
+\alpha^2
\left(
-f(u)\mathrm{d}t^2
+\mathrm{d}\boldsymbol{x}_{n}^{\,2}
\right)
\right],
\qquad
f(u)=1-u^{D-1},
\qquad
n=D-2,
\label{eq:background-metric}
\end{equation}
\begin{equation}
T=\frac{D-1}{4\pi}\alpha.
\label{eq:hawking-temperature}
\end{equation}
The conformal boundary is at $u=0$ and the nonextremal horizon at $u=1$, so
every radial integral below runs over $0\leq u\leq1$.  All boundary
quantities---temperature, chemical potential, charge density and
momentum---refer to the conformal frame in which the boundary metric is
$g^{(0)}_{ab}=\eta_{ab}$.  This frame is fixed by the asymptotic coordinate
$z_{\mathrm{FG}}=(u/\alpha)[1+O(u^{D-1})]$.

A homogeneous background carries a radial scalar profile and an electric
potential.  In the gauge in which the scalar is real, $\widetilde\Psi=\psi(u)$
and $\widetilde A=\varphi(u)\,\mathrm dt$.  The two profiles obey
\begin{align}
\psi''
+\left(\frac{f'}{f}-\frac{D-2}{u}\right)\psi'
+\left(
\frac{q^2\varphi^2}{\alpha^2f^2}
-\frac{m^2L^2}{u^2f}
\right)\psi
&=0,
\label{eq:background-scalar-equation}
\\
\varphi''
-\frac{D-4}{u}\varphi'
-\frac{2g_F^2q^2L^2}{u^2f}\psi^2\varphi
&=0,
\label{eq:background-maxwell-equation}
\end{align}
and regularity at the horizon requires
\begin{equation}
\varphi(1)=0,
\qquad
\psi'(1)=-\frac{m^2L^2}{D-1}\psi(1).
\label{eq:horizon-regularity-conditions}
\end{equation}
Near the boundary the two profiles behave as
\begin{equation}
\psi
=
\psi_-u^{\Delta_-}+\psi_+u^{\Delta_+}+\cdots,
\qquad
\varphi
=
\mu-\varrho u^{D-3}+\cdots,
\qquad
\Delta_\pm=\frac{D-1}{2}\pm\nu.
\label{eq:boundary-expansions}
\end{equation}
Here $\nu=\sqrt{(D-1)^2/4+m^2L^2}>0$.  We impose standard quantization with
$\psi_-=0$, so that the condensate forms spontaneously: $\psi_+$ determines
the condensate and $\mu$ is the chemical potential.  The case $\nu=0$, which
saturates the Breitenlohner--Freedman bound, and alternative quantization are
outside the scope of the results below.  The coefficient $\varrho$ gives the
physical charge density,
\begin{equation}
\mathcal J^t=(D-3)\frac{L^{D-4}\alpha^{D-3}}{g_F^2}\varrho.
\label{eq:physical-charge-density}
\end{equation}

For a regular condensed solution $S$ at $0<T<T_{\mathrm c}$, define
the uncondensed solution $N^\ast$ on the same probe geometry at the same
temperature. With $\psi=0$, the Maxwell equation
\eqref{eq:background-maxwell-equation} and the horizon condition
\eqref{eq:horizon-regularity-conditions} give
\[
\psi_{N^\ast}(u)=0,\qquad
\varphi_{N^\ast}(u)=\varrho_{N^\ast}\bigl(1-u^{D-3}\bigr).
\]
At matched physical density $\mathcal J^t$, Eq.~\eqref{eq:physical-charge-density}
sets $\varrho_{N^\ast}=\varrho_S$. For comparisons across temperatures at
fixed $\mathcal J^t$, the common density coefficient scales as
$\varrho\propto T^{-(D-3)}$. At matched chemical potential we set
$\varphi_{N^\ast}(0)=\mu_S$ and use the reservoir prescription below.
We use this matched transverse response to isolate the condensate
contribution in Section~\ref{sec:renormalized-matter} and to obtain bounds
on the London depth and the screening correction in
Section~\ref{sec:exact-response-theorem}.

Once the boundary photon becomes dynamical
(Section~\ref{subsec:dynamical-em}), Gauss's law requires the homogeneous
background to be electrically neutral. The external charge density must obey
\begin{equation}
\mathcal J_{\mathrm{ext}}^t=-\mathcal J^t.
\label{eq:electric-background-compensation}
\end{equation}
We model the compensating charge as a rigid external background, as for the
ions in a metal in the static approximation. It is identical for $S$ and $N^\ast$ at
matched density. At matched $\mu$, their densities can differ, and the
reservoir supplies the required charge for each background. The photon
action and the neutrality condition are common to the comparison. The
rigid charge has zero transverse response, and the transverse probe
current is varied independently.

With zero scalar source, the near-boundary expansion gives
\begin{equation}
u^{2-D}\psi^2(u)
=
O\!\left(u^{1+2\nu}\right).
\label{eq:condensate-uv-falloff}
\end{equation}
This falloff makes the condensate term $V$ in
Eq.~\eqref{eq:radial-PV-definitions} integrable at the boundary.

\subsection{Transverse radial problem}
\label{subsec:normalized-profile}
\label{subsec:quadratic-transverse-action}

A weak static magnetic perturbation is described by a transverse boundary
vector potential.  We take its momentum along $x$ and its polarization along
$y$, and write its extension into the bulk as the boundary amplitude times a
radial profile normalized to one at the boundary:
\begin{equation}
\mathcal A_y(k)
\equiv
\lim_{u\to0}\delta\widetilde A_y(u,k),
\qquad
\delta\widetilde A_y(u,k)
=
\mathcal A_y(k)a(u,k),
\qquad
a(0,k)=1.
\label{eq:normalized-profile}
\end{equation}
The perturbation is static and varies along the boundary as $e^{\mathrm ikx}$;
its magnetic field is $\mathcal F_{xy}=\mathrm ik\mathcal A_y$.  Throughout,
$k^2=\delta^{ij}k_ik_j\geq0$ is real unless continuation to imaginary momentum
is stated explicitly.  Coefficients at $k=0$ are taken in the long-wavelength transverse limit.

To write the radial problem compactly, we introduce the flux and susceptibility prefactors,
\begin{equation}
\mathcal N_D
\equiv
\frac{L^{D-4}\alpha^{D-3}}{g_F^2},
\qquad
\mathcal M_D
\equiv
\frac{\mathcal N_D}{\alpha^2}
=
\frac{L^{D-4}\alpha^{D-5}}{g_F^2},
\label{eq:response-normalizations}
\end{equation}
the dimensionless momentum $z$, and three radial functions:
\begin{equation}
\begin{aligned}
z&\equiv\frac{k^2}{\alpha^2},
&
a(u,z)&\equiv a(u,k),
\\
P(u)&\equiv f(u)u^{4-D},
&
w(u)&\equiv u^{4-D},
\\
V(u)&\equiv2g_F^2q^2L^2u^{2-D}\psi^2(u).
\end{aligned}
\label{eq:radial-PV-definitions}
\end{equation}
The functions $P$ and $w$ are fixed by the geometry.  The function $V\geq0$
is the mass that the condensate gives to the bulk gauge field.

With this notation, the bulk action to second order in $\delta\widetilde A_y$
is
\begin{equation}
\begin{aligned}
S_y^{(2)}
=
-\frac{\mathcal N_D}{2}
\int\!\mathrm{d}u\,\mathrm{d}^{D-1}x
\Bigl[
&f(u)u^{4-D}
\left(\partial_u\delta\widetilde A_y\right)^2
+\frac{u^{4-D}}{\alpha^2}
\left(\partial_x\delta\widetilde A_y\right)^2
\\
&+2g_F^2q^2L^2u^{2-D}\psi^2(u)
\left(\delta\widetilde A_y\right)^2
\Bigr].
\end{aligned}
\label{eq:quadratic-transverse-action}
\end{equation}
The static radial energy is minus this action per unit time. At given
$z$, fixing $\mathcal A_y(k)$ imposes the inhomogeneous Dirichlet datum
$a(0,z)=1$ on the normalized profile. Variations therefore have
$\delta a(0,z)=0$. Stationarity gives
\begin{equation}
\left(Pa'\right)'
=
\left(V+zw\right)a,
\qquad
a(0,z)=1,
\qquad
\lim_{u\to1}P(u)a'(u,z)=0.
\label{eq:normalized-profile-sturm-liouville}
\end{equation}
Horizon regularity supplies the other endpoint condition. The
prescribed potential determines the radial profile, and its boundary
flux determines the induced matter current. The transverse equation
decouples from metric perturbations in the probe limit.

The current induced on the boundary is the radial flux of this profile.  We
describe it by the canonical momentum conjugate to $\delta\widetilde A_y$,
taken per unit boundary amplitude:
\begin{equation}
\pi_y(u,k)
=
\mathcal A_y(k)\Pi(u,k),
\qquad
\Pi(u,k)
=
-\mathcal N_D P(u)\partial_u a(u,z).
\label{eq:radial-canonical-momentum}
\end{equation}
By the radial equation, this flux changes along $u$ only through the mass
and gradient terms, and it vanishes at the horizon:
\begin{equation}
\Pi'(u,k)
=
-\mathcal N_D
\left[V(u)+z w(u)\right]a(u,z),
\qquad
\Pi(1,k)=0.
\label{eq:radial-momentum-flow}
\end{equation}
At a boundary cutoff $u=\epsilon$ the outward normal points toward decreasing
$u$, so the current induced at the cutoff is $-\pi_y$.

\subsection{Regulated response}
\label{subsec:regulated-generating-functional}
\label{subsec:transverse-response}

For $D\geq5$ the momentum-dependent response is ultraviolet divergent.
We evaluate the radial flux at a cutoff $u=\epsilon$ before renormalizing
it in Section~\ref{sec:renormalized-matter}.  Let $W_{\mathrm{reg}}$ be the
Lorentzian on-shell matter action per unit time.  Its quadratic part in the
boundary amplitude defines the regulated kernel:
\begin{equation}
W_{\mathrm{reg}}^{(2)}
[\mathcal A;\epsilon]
=
\frac12
\int\!\frac{\mathrm{d}^n k}{(2\pi)^n}\,
\mathcal A_y(-k)
\Pi_T^{\mathrm{os}}(k;\epsilon)
\mathcal A_y(k),
\label{eq:regulated-onshell-functional}
\end{equation}
\begin{equation}
\Pi_T^{\mathrm{os}}(k;\epsilon)
=
-a(\epsilon,z)\Pi(\epsilon,k).
\label{eq:regulated-onshell-kernel}
\end{equation}
For the unit boundary source in Eq.~\eqref{eq:normalized-profile}, the
outward flux is $\widehat\Pi_T=-\Pi(\epsilon,k)$. The potential at the
cutoff is $a(\epsilon,z)$, so the quadratic action in
Eq.~\eqref{eq:regulated-onshell-kernel} contains the product
$a(\epsilon,z)\widehat\Pi_T$. Integrating the flux equation
\eqref{eq:radial-momentum-flow} to the horizon gives
\begin{equation}
\widehat\Pi_T(k;\epsilon)
=
-\mathcal N_D
\int_\epsilon^1\!\mathrm{d}u\,
\left[V(u)+z w(u)\right]a(u,z).
\label{eq:exact-response-kernel}
\end{equation}
The radial energy proof in Appendix~\ref{appA:quadratic-functional}
imposes Dirichlet data directly at $u=\epsilon$. For unit cutoff potential
the flux is $\widehat\Pi_T/a(\epsilon,z)$, while the on-shell action for
unit asymptotic source uses $a(\epsilon,z)\widehat\Pi_T$. These factors
change the regulated kernels at finite $\epsilon$. Their effects on the
$k^0$ and $k^2$ coefficients vanish as $\epsilon\to0$, so we use
$\widehat\Pi_T$ below. Appendix~\ref{subsec:exact-kernel-ordering}
establishes the corresponding agreement for the difference of the two
branches at arbitrary fixed real momentum.

The choice of transverse direction is arbitrary. For $k\ne0$, current
conservation, isotropy and parity give one scalar response for every
polarization perpendicular to $\boldsymbol k$. With momentum along $x$,
the projector in Eq.~\eqref{eq:holographic-polarization-hessian} has
$P_{yy}^T=1$, so the $y$ component gives that scalar directly. At $k=0$
we use its limit along a fixed momentum direction.

\subsection{The two coefficients needed for renormalization}
\label{subsec:zero-mode-gradient-response}

The London depth involves only the first two terms of the response at small
$k$, so we renormalize through $O(k^2)$ here.  Higher-gradient subtractions
are needed for the full response from $D=7$ onward
(Section~\ref{subsec:dimensionless-matching}).  We therefore expand the
regulated response as
$\widehat\Pi_T=-\rho_s(\epsilon)+\chi_T(\epsilon)k^2+O(k^4)$ and express both
coefficients through $a_0(u)=a(u,0)$, the zero-momentum solution of
the same Dirichlet problem with $a_0(0)=1$. At $k=0$,
Eq.~\eqref{eq:exact-response-kernel} gives the stiffness directly.  For the
$k^2$ coefficient, an integration-by-parts identity removes the need to solve
for the $O(k^2)$ correction to the profile:
\begin{equation}
\begin{aligned}
\lim_{\epsilon\to0}\widehat\Pi_T(0;\epsilon)
&=-\rho_s,
\\
\rho_s
&=
\mathcal N_D\int_0^1\!\mathrm{d}u\,V(u)a_0(u)
\\
&=
2q^2L^{D-2}\alpha^{D-3}
\int_0^1\!\mathrm{d}u\,
u^{2-D}\psi^2(u)a_0(u).
\end{aligned}
\label{eq:exact-superfluid-stiffness}
\end{equation}
\begin{equation}
\chi_T(\epsilon)
=
-\mathcal M_D
\int_\epsilon^1\!\mathrm{d}u\,
u^{4-D}a_0^2(u)
+o(1),
\qquad
\epsilon\to0.
\label{eq:chiT-zero-mode-representation}
\end{equation}
The derivation of Eq.~\eqref{eq:chiT-zero-mode-representation} is given in
Appendix~\ref{appA:zero-mode-reduction}.

On $N^\ast$, setting $\psi=0$ removes $V$ from the transverse equation.
The matched density fixes the background electric potential, but only the
geometric weights $P$ and $w$ enter the transverse response at fixed $T$.
At $k=0$, Eq.~\eqref{eq:normalized-profile-sturm-liouville} gives a
constant radial flux. Horizon regularity sets it to zero, so the
unit-source solution is $a_{0,N^\ast}=1$. Its stiffness vanishes by
Eq.~\eqref{eq:exact-superfluid-stiffness}, and its susceptibility is
obtained by setting $a_0=1$ in Eq.~\eqref{eq:chiT-zero-mode-representation}.
At finite $k$ the term $zw$ drives a radial variation even on $N^\ast$.

For a condensate, the near-boundary expansion gives
\begin{equation}
a_0(u)
=
1+c_0u^{D-3}+o(u^{D-3}),
\qquad
u^{4-D}\left[1-a_0^2(u)\right]
=
O(u).
\label{eq:zero-mode-boundary-asymptotics}
\end{equation}
The scalar falloff in Eq.~\eqref{eq:condensate-uv-falloff} makes the
stiffness finite. Equation~\eqref{eq:zero-mode-boundary-asymptotics}
shows that replacing the uncondensed profile by $a_0$ also changes the
susceptibility by a finite amount. This leaves a single Maxwell integral
to examine in Eq.~\eqref{eq:Maxwell-contact-decomposition}.

%% file: section-3.tex

\section{Holographic renormalization and the physical photon kernel}
\label{sec:renormalized-matter}

We first subtract the common ultraviolet divergence, where present, to
obtain the matter susceptibility $\chi_T^{\mathrm R}$ at prescribed
vector potential. We then add the boundary photon. The resulting inverse
propagator fixes the magnetic-gradient coefficient $\kappa_m$ and the
condition for a screening pole.

\subsection{Ultraviolet behavior and subtraction in each dimension}
\label{subsec:renormalization}

Writing $a_0^2=1-(1-a_0^2)$ in Eq.~\eqref{eq:chiT-zero-mode-representation}
separates the response of the uncondensed solution from the change due
to condensation,
\begin{equation}
\chi_T(\epsilon)
=
-\mathcal M_D
\int_\epsilon^1\!\mathrm{d}u\,u^{4-D}
+
\mathcal M_D I_D[a_0]
+o(1),
\qquad
I_D[a_0]
\equiv
\int_0^1\!\mathrm{d}u\,u^{4-D}
\bigl(1-a_0^2\bigr).
\label{eq:Maxwell-contact-decomposition}
\end{equation}
The first term in Eq.~\eqref{eq:Maxwell-contact-decomposition} is the
common Maxwell integral. It gives the regulated susceptibility of $N^\ast$,
up to terms vanishing as $\epsilon\to0$, and occurs with the same
coefficient on $S$ at the same temperature. The second term is finite
because $u^{4-D}(1-a_0^2)=O(u)$. Thus every ultraviolet divergence at
order $k^2$ lies in the first term. The integral is finite in $D=4$,
logarithmically divergent in $D=5$, and power-divergent for $D>5$.

The divergent part is a state-independent Maxwell contact term in the
current response. We subtract it with a boundary Maxwell action built
from the induced metric $\gamma_{ab}$ at the cutoff and the pullback
$\widetilde F_{ab}$ of the bulk field strength
\cite{deHaro:2000vlm,Bianchi:2001kw,Skenderis:2002wp}. In boundary
dimension $d=4$ this action is marginal and its coefficient depends on
an electromagnetic reference scale $M_R$. The divergent counterterms are
\begin{equation}
S_{\mathrm{ct}}^{\mathrm{div}}
=
-\frac{L}{4g_F^2}
\ln\!\left(\frac{M_R\epsilon}{\alpha}\right)
\int_{u=\epsilon}\!\mathrm{d}^4x\,
\sqrt{-\gamma}\,\widetilde F_{ab}\widetilde F^{ab},
\qquad D=5,
\label{eq:log-counterterm}
\end{equation}
\begin{equation}
S_{\mathrm{ct}}^{\mathrm{div}}
=
\frac{L}{4g_F^2(D-5)}
\int_{u=\epsilon}\!\mathrm{d}^{D-1}x\,
\sqrt{-\gamma}\,\widetilde F_{ab}\widetilde F^{ab},
\qquad D>5.
\label{eq:power-counterterm}
\end{equation}
For $D=4$ the susceptibility needs no subtraction at this order.
The stiffness is finite in every dimension considered here, and the
local Maxwell terms vanish at $k=0$. Appendix~\ref{appB:covariant-counterterms}
derives the cutoff scaling and the sign of their contribution to the response.

Holographic renormalization also allows a finite local term, which may be
added in every dimension.  With the boundary field strength
$\mathcal F_{ab}=\partial_a\mathcal A_b-\partial_b\mathcal A_a$, indices raised by
$g_{ab}^{(0)}$, it reads
\begin{equation}
S_{\mathrm{ct}}^{\mathrm{fin}}
=
\frac{\delta c_D}{4}
\int\!\mathrm{d}^{D-1}x\,
\sqrt{-g^{(0)}}\,
\mathcal F_{ab}\mathcal F^{ab}.
\label{eq:finite-counterterm}
\end{equation}

To compare these boundary terms with the response of
Section~\ref{sec:radial-problem}, we translate them into contributions to
$\chi_T$.  Static Lorentzian actions are converted into quantities per unit
time by dividing all of them by the same time interval
$\mathcal T=\int\mathrm dt$, so that
$W_{\mathrm{reg}}=S_{\mathrm M}^{\mathrm{os}}/\mathcal T$ and
$W_{\mathrm{ct}}^X=S_{\mathrm{ct}}^X/\mathcal T$.  A local Maxwell term with
coefficient $c/4$ then contributes $+ck^2P_{ij}^T$ to the transverse response,
and the divergent counterterms contribute
\begin{equation}
\chi_T^{\mathrm{ct,div}}(\epsilon;M_R)
=
\begin{cases}
0,&D=4,\\[0.4ex]
-\dfrac{L}{g_F^2}
\ln\!\left(\dfrac{M_R\epsilon}{\alpha}\right),&D=5,\\[1.2ex]
\dfrac{\mathcal M_D}{D-5}\epsilon^{5-D},&D>5.
\end{cases}
\label{eq:counterterm-gradient-response}
\end{equation}
For $D\geq5$, adding Eq.~\eqref{eq:counterterm-gradient-response} to the
first term of Eq.~\eqref{eq:Maxwell-contact-decomposition} cancels its
divergent part on both branches. The finite Maxwell remainder enters the
renormalized susceptibility below.

\subsection{Renormalized matter susceptibility}
\label{subsec:reference-scheme}

Adding the counterterms and removing the cutoff gives the renormalized
matter functional through $O(k^2)$. At higher orders we include the local
subtractions required in each dimension. Differentiation with respect to
the prescribed vector potential gives the current and its response,

\begin{equation}
W_{\mathrm{holo}}^{\mathrm R}[\mathcal A]
\equiv
\lim_{\epsilon\to0}
\left[
W_{\mathrm{reg}}[\mathcal A;\epsilon]
+W_{\mathrm{ct}}^{\mathrm{div}}
[\mathcal A;\epsilon,M_R]
+W_{\mathrm{ct}}^{\mathrm{fin}}
[\mathcal A;M_R,\delta c_D]
\right],
\label{eq:renormalized-holographic-functional}
\end{equation}
\begin{align}
\mathcal J_i^{\mathrm R}(k)
&\equiv
\frac{\delta W_{\mathrm{holo}}^{\mathrm R}}
{\delta\mathcal A_i(-k)},
\label{eq:renormalized-induced-current}
\\
\Pi_{ij}^{\mathrm R}(k)
&\equiv
\left.
\frac{\delta^2W_{\mathrm{holo}}^{\mathrm R}}
{\delta\mathcal A_i(-k)\delta\mathcal A_j(k)}
\right|_{\mathcal A=0}
=
P_{ij}^{T}(k)\Pi_T^{\mathrm R}(k),
\qquad
P_{ij}^{T}
=
\delta_{ij}-\frac{k_i k_j}{k^2},
\label{eq:holographic-polarization-hessian}
\end{align}
and to linear order the current is
\begin{equation}
\mathcal J_i^{\mathrm R}(k)
=
\Pi_{ij}^{\mathrm R}(k)\mathcal A_j(k)+O(\mathcal A^2),
\qquad
\Pi_T^{\mathrm R}(k)
=
-\rho_s+\chi_T^{\mathrm R}k^2+O(k^4).
\label{eq:renormalized-response}
\end{equation}
The $k^2$ term is the magnetization current at prescribed vector potential,
with magnetization proportional to the magnetic field and coefficient
$\chi_T^{\mathrm R}$. To evaluate that coefficient, subtract the ultraviolet
part of the Maxwell integral in
Eq.~\eqref{eq:Maxwell-contact-decomposition}. The finite remainder depends
on temperature through $\alpha$:
\begin{equation}
\mathcal M_D\mathfrak c_D(x_R)
\equiv
\lim_{\epsilon\to0}
\left[
-\mathcal M_D\int_\epsilon^1\!\mathrm{d}u\,u^{4-D}
+\chi_T^{\mathrm{ct,div}}(\epsilon;M_R)
\right],
\qquad
x_R\equiv\frac{M_R}{\alpha},
\label{eq:finite-Maxwell-remainder-definition}
\end{equation}
\begin{equation}
\mathfrak c_D(x_R)
\equiv
\begin{cases}
-1,&D=4,\\[1.2ex]
-\ln x_R,&D=5,\\[1.2ex]
\dfrac{1}{D-5},&D>5.
\end{cases}
\label{eq:reference-scheme-normal-remainder}
\end{equation}
The optional finite term of Eq.~\eqref{eq:finite-counterterm} adds a
constant $\delta c_D$ of mass dimension $D-5$, which we express in units of
the reference scale:
\begin{equation}
\delta c_D=\frac{L^{D-4}}{g_F^2}M_R^{D-5}\widehat c_D
=\mathcal M_D x_R^{D-5}\widehat c_D.
\label{eq:finite-representative-parameter}
\end{equation}
On the condensed solution the renormalized matter susceptibility is
\begin{equation}
\chi_{T,S}^{\mathrm R}
=\underbrace{\mathcal M_D\mathfrak c_D(x_R)}_{\text{Maxwell remainder}}
+\underbrace{\mathcal M_D I_D[a_0]}_{\text{condensate correction}}
+\underbrace{\delta c_D}_{\text{finite local convention}}.
\label{eq:renormalized-response-three-term-decomposition}
\end{equation}
On the matched uncondensed solution $a_0=1$, so $I_D[1]=0$ and
$\chi_{T,N^\ast}^{\mathrm R}=\mathcal M_D\mathfrak c_D(x_R)+\delta c_D$.
Subtracting this susceptibility from that on $S$ isolates the change
in the induced matter current at order $k^2$:
\begin{equation}
\Delta\chi_T^{\mathrm R}
\equiv\chi_{T,S}^{\mathrm R}-\chi_{T,N^\ast}^{\mathrm R}
=\mathcal M_D I_D[a_0].
\label{eq:renormalized-state-dependent-gradient-difference}
\end{equation}
Both the Maxwell remainder and the finite contact term cancel in this
difference. Consequently $-\Delta\chi_T^{\mathrm R}$ gives the
$k^2$ coefficient of the photon-kernel difference at fixed photon
action. Together with the stiffness it will determine the spatial
spread of the added current in Section~\ref{subsec:finite-momentum-envelope}.
For individual coefficients we use $\widehat c_D=0$ and specify the
photon coupling at $M_R$. Appendix~\ref{app:natsuume-okamura} gives the
conversion to the earlier Meissner convention.

\subsection{Boundary gauging, field energy and driven response}
\label{sec:renormalized-em}
\label{subsec:dynamical-em}

To describe screening we let the boundary vector potential respond to
currents by adding a finite Maxwell action. With source dimension
$[\mathcal A_a]=1$, we express the inverse coupling in units of $M_R$:
\begin{equation}
[e_R^{-2}]=d-4=D-5,
\qquad
\widehat e_R^{-2}(M_R)\equiv M_R^{5-D}e_R^{-2}(M_R),
\qquad
e_R^{-2}(M_R)=M_R^{D-5}\widehat e_R^{-2}(M_R).
\label{eq:Maxwell-reference-normalization}
\end{equation}
The reference scale $M_R$ is independent of the thermal scale $\alpha$ and of
the cutoff scale $\alpha/\epsilon$.  The finite photon action is
\begin{equation}
S_{\mathrm{dyn}}
=-\frac{1}{4e_R^2}
\int\!\mathrm{d}^{D-1}x\,\sqrt{-g^{(0)}}\,
\mathcal F_{ab}\mathcal F^{ab}
=-\mathcal T\Gamma_{\mathrm{EM}}^{\mathrm R}
\quad\text{(static magnetic sector)},
\label{eq:finite-dynamical-Maxwell-action}
\end{equation}
where $\Gamma_{\mathrm{EM}}^{\mathrm R}$ is the positive Maxwell energy of a
static magnetic field.

We obtain $W_{\mathrm{holo}}^{\mathrm R}[\mathcal A]$ from the
fixed-potential Dirichlet problem in Section~\ref{subsec:normalized-profile}.
The static Lorentzian matter action enters the field energy with a minus sign. After adding the
boundary Maxwell energy, we couple the field to a prescribed transverse
current $\mathcal J_{\mathrm{ext}}^i$ and vary the resulting functional
with respect to $\mathcal A$:
\begin{equation}
\begin{aligned}
W_{\mathrm{holo}}^{\mathrm R}[\mathcal A]
&: &&\text{matter response at fixed }\mathcal A,
\\
\Gamma_{\mathrm{eff}}^{\mathrm R}[\mathcal A]
&\equiv \Gamma_{\mathrm{EM}}^{\mathrm R}[\mathcal A]
-W_{\mathrm{holo}}^{\mathrm R}[\mathcal A]
&&\text{total field energy},
\\
\Gamma_{\mathrm{tot}}^{\mathrm R}
[\mathcal A;\mathcal J_{\mathrm{ext}}]
&\equiv \Gamma_{\mathrm{eff}}^{\mathrm R}[\mathcal A]
-\int\mathcal A_i\mathcal J_{\mathrm{ext}}^i
&&\text{field driven by }\mathcal J_{\mathrm{ext}}.
\end{aligned}
\label{eq:functional-hierarchy}
\end{equation}

The full transverse kernel is the coefficient of the quadratic field energy on either solution:
\begin{equation}
\Gamma_{\mathrm{eff}}^{\mathrm R(2)}
=
\frac12
\int\!\frac{\mathrm{d}^n k}{(2\pi)^n}\,
\mathcal A_i(-k)P_{ij}^{T}(k)
\mathcal K_T^{\mathrm R}(k)\mathcal A_j(k),
\qquad
\mathcal K_T^{\mathrm R}(k)
=
\frac{k^2}{e_R^2}-\Pi_T^{\mathrm R}(k).
\label{eq:static-transverse-inverse-propagator}
\end{equation}
Higher-derivative photon terms, if retained, add to $k^2e_R^{-2}$.
Stationarity of $\Gamma_{\mathrm{tot}}^{\mathrm R}$ gives the vector
potential produced by the transverse probe current:
\begin{equation}
\frac{\delta\Gamma_{\mathrm{tot}}^{\mathrm R}}
{\delta\mathcal A_i(-k)}
=0
\qquad\Longrightarrow\qquad
\mathcal K_T^{\mathrm R}(k)\mathcal A_i(k)
=
\mathcal J_{\mathrm{ext}}^i(k),
\qquad
k_i\mathcal A_i
=
k_i\mathcal J_{\mathrm{ext}}^i
=0.
\label{eq:driven-boundary-Maxwell-equation}
\end{equation}
In the radial description this equation is a mixed boundary condition.
It balances the boundary Maxwell term, proportional to the boundary
value, with the renormalized matter flux and the prescribed current.
Setting $\mathcal J_{\mathrm{ext}}=0$ lets us look for nonzero solutions
at momenta selected by the full kernel.

For the Maxwell photon of Eq.~\eqref{eq:static-transverse-inverse-propagator},
the two full kernels and their long-wavelength expansions are
\begin{equation}
\begin{aligned}
\mathcal K_S(k)&=k^2e_R^{-2}-\Pi_{T,S}^{\mathrm R}(k)
=\rho_s+\kappa_{m,S}k^2+O(k^4),\\
\mathcal K_{N^\ast}(k)&=k^2e_R^{-2}-\Pi_{T,N^\ast}^{\mathrm R}(k)
=\kappa_{m,N^\ast}k^2+O(k^4).
\end{aligned}
\label{eq:magnetic-gradient-coefficient}
\end{equation}
To obtain $\Pi_{T,N^\ast}^{\mathrm R}(k)$ at finite momentum, solve the
unit-source Dirichlet problem~\eqref{eq:normalized-profile-sturm-liouville}
with $V=0$ and use the same flux prescription and subtractions as on $S$
(Section~\ref{subsec:zero-mode-gradient-response}).
On either solution $X$, $\kappa_{m,X}=e_R^{-2}-\chi_{T,X}^{\mathrm R}$
is the coefficient of the magnetic field energy,
\begin{equation}
\Gamma_{\mathrm{grad},X}^{(2)}
=
\frac{\kappa_{m,X}}{4}
\int\!\mathrm{d}^{D-2}x\,
\mathcal F_{ij}\mathcal F^{ij}.
\label{eq:magnetic-gradient-energy}
\end{equation}
On $S$ we write $\kappa_m=\kappa_{m,S}$. For $\kappa_m>0$ we define the permeability $\mu_m=\kappa_m^{-1}$ and
the London depth $\lambda_{\mathrm L}^2=\kappa_m/\rho_s$. In three spatial
dimensions the gradient energy is $\int\mathrm d^3x\,\boldsymbol B^2/(2\mu_m)$.
A positive $\rho_s$ keeps the kernel positive near $k=0$ even when
$\kappa_m<0$, whereas a real London depth requires $\kappa_m>0$.

\subsection{What the renormalization fixes}
\label{subsec:scheme-independence}
\label{subsec:dimensionless-matching}

\paragraph{Contact-term invariance of the photon kernel.}
The contact term can be moved between the matter and the photon.  Two
subtraction conventions describe the same photon theory only if they are
related by
\begin{equation}
\chi_T^{\mathrm R}
\longrightarrow
\chi_T^{\mathrm R}+\delta c,
\qquad
e_R^{-2}
\longrightarrow
e_R^{-2}+\delta c.
\label{eq:scheme-shift}
\end{equation}
The two shifts cancel in $\Gamma_{\mathrm{eff}}^{\mathrm R}$ and therefore
in the full photon kernel.  At order $k^2$ the invariant coefficient is
$\kappa_m=e_R^{-2}-\chi_T^{\mathrm R}$, while its decomposition depends on
the contact convention.  A shift of the matter contact term at fixed $e_R$
changes the kernel and thus changes the photon theory.

\paragraph{Reference gradient coefficient.}
Equation~\eqref{eq:magnetic-gradient-coefficient} identifies $\kappa_{m,N^\ast}$
as the leading coefficient of the uncondensed photon kernel. Substituting
the Maxwell remainder of Eq.~\eqref{eq:reference-scheme-normal-remainder}
with $\widehat c_D=0$ and $\alpha=4\pi T/(D-1)$ gives
\begin{equation}
\begin{aligned}
\kappa_{m,N^\ast}
&=e_R^{-2}-\chi_{T,N^\ast}^{\mathrm R}
=e_R^{-2}-\mathcal M_D\mathfrak c_D(x_R)
\\
&=e_R^{-2}+
\begin{cases}
\dfrac{3}{4\pi g_F^2\,T},&D=4,\\[1.4ex]
\dfrac{L}{g_F^2}\ln\dfrac{M_R}{\pi T},&D=5,\\[1.4ex]
-\dfrac{\mathcal M_D}{D-5},&D>5.
\end{cases}
\end{aligned}
\label{eq:normal-state-gradient-temperature}
\end{equation}
This is the coefficient used in the upper estimate of the London depth
(Section~\ref{subsec:london-bounds}). At fixed photon theory the
temperature difference $\kappa_{m,N^\ast}(T)-\kappa_{m,N^\ast}(T_0)$
comes entirely from the matter term in
Eq.~\eqref{eq:normal-state-gradient-temperature}. Its temperature
dependence is independent of the contact convention and follows from
the probe Maxwell equation (Appendix~\ref{appB:cutoff-cancellation}).

\paragraph{Running charge in $D=5$.}
At $D=5$ the reference scale appears explicitly in
Eq.~\eqref{eq:normal-state-gradient-temperature}, and a change of $M_R$ must
be compensated by the photon coupling:
\begin{equation}
\frac{\mathrm{d}\chi_T^{\mathrm R}}{\mathrm{d}\ln M_R}
=
-\frac{L}{g_F^2},
\qquad
\frac{\mathrm{d}e_R^{-2}}{\mathrm{d}\ln M_R}
=
-\frac{L}{g_F^2},
\qquad
\frac{\mathrm{d}\kappa_m}{\mathrm{d}\ln M_R}
=0.
\label{eq:D5-scale-shift}
\end{equation}
The boundary charge therefore runs logarithmically, as in quantum
electrodynamics, with the coefficient $L/g_F^2$ supplied by the strongly
coupled matter.  Integrating Eq.~\eqref{eq:D5-scale-shift} gives the inverse
charge at an arbitrary scale $M$,
$e_R^{-2}(M)=e_R^{-2}(M_R)+(L/g_F^2)\ln(M_R/M)$, and comparison with
Eq.~\eqref{eq:normal-state-gradient-temperature} gives
$\kappa_{m,N^\ast}=e_R^{-2}(M=\pi T)$ in the stated contact convention.
Observables are independent of $M_R$. The running charge introduces a
Landau scale, and the photon description applies at momenta and temperatures
well below it. The AdS$_5$ double-trace construction exhibits the corresponding
ultraviolet instability \cite{Ishigaki:2026scheme}.

\paragraph{Higher dimensions.}
For $D>5$ the boundary photon is an effective theory with a cutoff, and
higher-derivative photon terms are independent input.  At full momentum and
$D\geq7$, further local subtractions are required: $\mathcal F_{ab}\Box\mathcal
F^{ab}$ first contributes at $k^4$, logarithmically at $D=7$ and as a power at
larger $D$ \cite{Bianchi:2001kw,Skenderis:2002wp,Marolf:2006nd}.  Common local terms cancel in the difference between $S$ and $N^\ast$.
The full kernel used to find screening poles still requires their
coefficients. Appendix~\ref{app:renormalization} gives the matching data
needed to compare different dimensions. Table~\ref{tab:dimension-map}
summarizes the results.

\begin{table}[tbp]
\centering
\small
\setlength{\tabcolsep}{4pt}
\renewcommand{\arraystretch}{1.3}
\begin{tabular}{@{}>{\raggedright\arraybackslash}p{1.2cm}
>{\raggedright\arraybackslash}p{1.8cm}
>{\raggedright\arraybackslash}p{2.4cm}
>{\raggedright\arraybackslash}p{2.6cm}
>{\raggedright\arraybackslash}p{3.0cm}
>{\raggedright\arraybackslash}p{2.2cm}@{}}
\hline
Bulk $D$ & UV behavior of $\chi_T$ & Counterterm & Boundary photon &
$\kappa_{m,N^\ast}-e_R^{-2}$ & Screening bracket\\
\hline
$4$ (2+1) & finite & none & $[e_R^2]=1$; super-renormalizable &
$3/(4\pi g_F^2T)$ & proved (Theorem~\ref{thm:screening-bracket})\\
$5$ (3+1) & logarithmic & Eq.~\eqref{eq:log-counterterm} & marginal; runs to a Landau pole &
$(L/g_F^2)\ln(M_R/\pi T)$ & open\\
$>5$ & power law & Eq.~\eqref{eq:power-counterterm}; $\mathcal F\Box\mathcal F$ from $D=7$ &
effective theory with a cutoff & $\propto-T^{D-5}$ & open\\
\hline
\end{tabular}
\caption{The static magnetic response dimension by dimension: ultraviolet
behavior of the matter susceptibility, the counterterm it requires, the
status of the boundary photon, and the matter contribution to the
reference photon gradient coefficient in the convention $\widehat c_D=0$
[Eq.~\eqref{eq:normal-state-gradient-temperature}]. The
boundary spacetime dimension is given in parentheses.  The screening bracket
of Section~\ref{subsec:screening-bracket} uses the finite $D=4$ kernel; in $D=5$
the running charge must be controlled first.}
\label{tab:dimension-map}
\end{table}

\Needspace{7\baselineskip}

\subsection{Screening length and the conditions for London theory}

A nonoscillatory exponential screening mode with decay length
$\lambda_{\mathrm{scr}}$ corresponds to a pole of the static photon
propagator at $k=\mathrm i/\lambda_{\mathrm{scr}}$.  The full kernel
continued to negative $k^2$ then satisfies
\begin{equation}
\mathcal K_T^{\mathrm R}
\!\left(k^2=-\lambda_{\mathrm{scr}}^{-2}\right)
=0.
\label{eq:exact-screening-zero}
\end{equation}
Section~\ref{subsec:screening-bracket} proves that the leading pole has
this form for the $D=4$ Maxwell photon.  This pole controls the far field
when the source excites it.

The London approximation replaces the full kernel by its first two terms.
Two diagnostics are the position of the London pole relative to the
thermal scale,
\begin{equation}
\frac{\lambda_{\mathrm L}^{-2}}{\alpha^2}\ll1,
\label{eq:London-validity-condition}
\end{equation}
and the size of the higher-order terms evaluated there,
\begin{equation}
\left|
\mathcal K_T^{\mathrm R}(k)
-\bigl(\rho_s+\kappa_m k^2\bigr)
\right|_{k^2=-\rho_s/\kappa_m}
\ll\rho_s.
\label{eq:London-remainder-condition}
\end{equation}
For the $D=4$ Maxwell photon, the nearest matter pole at
$k^2=-\ell_S^{-2}$ sets the Taylor radius of $\mathcal K_S$ in $k^2$.
It comes from the homogeneous Dirichlet spectrum before gauging
(Appendix~\ref{appA:matter-poles}). The London estimate lies inside
this disk when $\lambda_{\mathrm L}>\ell_S$.
Equation~\eqref{eq:screening-relative-error-bound} bounds the fractional
error in the length. In higher dimensions the remainder test requires
analyticity near the estimated pole. For $D>5$ the remainder also
includes the higher-derivative photon terms.
To establish that the approximate pole gives the leading decay length, one
must also locate and isolate the corresponding pole of the full propagator.
Section~\ref{subsec:screening-bracket} establishes this for the $D=4$ Maxwell
photon.

%% file: section-4.tex

\section{Bounds on stiffness, London depth, and magnetic screening}
\label{sec:exact-response-theorem}
\label{sec:analytical-properties}

The renormalized photon kernel of Section~\ref{sec:renormalized-matter}
determines the field energy at prescribed transverse potential and the
induced potential at prescribed transverse current. Denote the kernel
on either solution by $\mathcal K(k)$:
\begin{equation}
\begin{aligned}
\Gamma_{\mathrm{eff}}^{\mathrm R(2)}[\mathcal A^T]
&=\frac12\int\!\frac{\mathrm d^n k}{(2\pi)^n}\,
\mathcal A_i^T(-k)\mathcal K(k)\mathcal A_i^T(k),
\\
\mathcal A_y(k)&=\frac{\mathcal J_{\mathrm{ext}}^y(k)}{\mathcal K(k)}.
\end{aligned}
\label{eq:section-four-field-protocols}
\end{equation}
The first two coefficients of the kernel fix the local London depth.
To test that estimate we locate the screening pole at imaginary momentum
(Section~\ref{subsec:screening-bracket}). At real momentum we compare the
two branches at the same prescribed potential to find how the condensate
changes the current and the field energy
(Section~\ref{subsec:finite-momentum-envelope}).

\paragraph{Fixed data and comparisons.}
We work at fixed $D\geq4$ and $0<T<T_{\mathrm c}$, with source-free
standard quantization, $\nu>0$, and a regular charged condensate
$V\not\equiv0$. The comparisons below keep the geometry, bulk couplings,
subtraction convention and photon action fixed and use the matching and
neutrality conditions of Section~\ref{subsec:bulk-background}.
The real-momentum bounds of Section~\ref{subsec:finite-momentum-envelope}
apply to the matched kernel difference for every bulk $D\geq4$. The
screening-length bracket of Section~\ref{subsec:screening-bracket} is
proved for a $D=4$ Maxwell photon. In $D\geq5$, predictions from the
individual photon kernels are subject to the validity conditions in
Section~\ref{subsec:dimensionless-matching}.

\subsection{Stiffness and magnetic-gradient coefficient}
\label{subsec:exact-stiffness}

\paragraph{Radial attenuation in the long-wavelength limit.}
At fixed transverse source amplitude and phase sector, the $k\to0$ bulk
perturbation is $\mathcal A_y a_0(u)$. Here $a_0$ solves the Dirichlet
problem at $z=0$ with $a_0(0)=1$. The condensate makes it decrease
toward the horizon (Appendix~\ref{appA:zero-mode-bounds}):
\begin{equation}
0<a_0(u)\leq1,
\qquad
a_0'(u)\leq0,
\qquad
a_0(u)<1\quad\text{for }0<u\leq1.
\label{eq:a0-bound}
\end{equation}
The condensate attenuates the bulk vector potential along the radial
direction. We refer to this attenuation as radial screening.

\paragraph{Stiffness as a minimum energy.}
The stiffness is the transverse $k\to0$ energy coefficient:
$\tfrac12\rho_s|\mathcal A_y|^2$ per unit boundary volume, with
$\rho_s=\mathcal K_S(0)$.  It is the counterpart of the superfluid weight
$n_se^2/m$.  Local photon terms vanish as $k\to0$ at fixed source amplitude, so the
stiffness is determined by the bulk alone. The radial equation minimizes
the energy at fixed boundary amplitude, giving the equivalent form of
Eq.~\eqref{eq:exact-superfluid-stiffness}:
\begin{equation}
\rho_s
=\mathcal N_D\int_0^1\!\mathrm{d}u\,\bigl[P(a_0')^2+Va_0^2\bigr]
=\min_{b(0)=1}\,
\mathcal N_D\int_0^1\!\mathrm{d}u\,\bigl[P(b')^2+Vb^2\bigr].
\label{eq:stiffness-variational-principle}
\end{equation}
This is a minimum over profiles $b=a_0+\xi$ of finite radial energy
with $\xi(0)=0$. Holding the trace fixed eliminates its boundary
variation. The unique minimizer is the regular Dirichlet solution
$a_0$ (Appendix~\ref{subsec:cutoff-dtn}).

\paragraph{Upper bound from the constant profile.}
The minimum principle bounds $\rho_s$ from above by the energy of any trial
profile.  The simplest choice, $b=1$, neglects radial screening: the
condensate at every depth is taken to feel the full boundary vector
potential.  It gives the constant-profile stiffness $\rho_s^{\mathrm{cp}}$,
which requires only the background condensate $\psi$, and the bounds
\begin{equation}
0<\rho_s<\rho_s^{\mathrm{cp}},
\qquad
\rho_s^{\mathrm{cp}}
\equiv\mathcal N_D\int_0^1\!\mathrm{d}u\,V(u)
=2q^2L^{D-2}\alpha^{D-3}\int_0^1\!\mathrm{d}u\,u^{2-D}\psi^2(u).
\label{eq:rho-positive}
\end{equation}
The stiffness is positive because $V\not\equiv0$ and $a_0>0$. The upper
bound is strict because a constant profile cannot solve the radial equation
when $V\not\equiv0$. Both stiffnesses use the same condensed background.
The exact error in the constant-profile estimate is
\begin{equation}
\begin{aligned}
\rho_s^{\mathrm{cp}}-\rho_s
&=\mathcal N_D\int_0^1\!\mathrm{d}u\,
\bigl[P(a_0')^2+V(1-a_0)^2\bigr]
\\
&=\mathcal N_D\int_0^1\!\mathrm{d}u\,V(1-a_0)>0.
\end{aligned}
\label{eq:stiffness-relaxation-gap}
\end{equation}
The error is small when $a_0$ stays close to one where the condensate
mass $V$ is appreciable.

\paragraph{Magnetic-gradient coefficient.}
The stiffness in Eq.~\eqref{eq:exact-superfluid-stiffness} and the
susceptibility difference in Eq.~\eqref{eq:renormalized-state-dependent-gradient-difference}
involve the same zero-momentum profile,
\begin{equation}
\rho_s=\mathcal N_D\int_0^1\!\mathrm du\,V a_0,
\qquad
\Delta\chi_T^{\mathrm R}
=\frac{\mathcal N_D}{\alpha^2}\int_0^1\!\mathrm du\,w\,(1-a_0^2).
\label{eq:zero-mode-physical-weights}
\end{equation}
Radial attenuation reduces the magnetic-gradient energy stored in the
bulk relative to the $V=0$ profile. At each depth the fractional reduction
is $1-a_0^2$, and its weighted integral is finite by
Eq.~\eqref{eq:zero-mode-boundary-asymptotics}. With a common photon action
and contact convention, this reduction gives
\begin{equation}
\Delta\chi_T^{\mathrm R}>0,
\qquad
\kappa_{m,S}=\kappa_{m,N^\ast}-\Delta\chi_T^{\mathrm R}<\kappa_{m,N^\ast}.
\label{eq:magnetic-gradient-phase-inequality}
\end{equation}
For positive gradient coefficients the permeability consequently
increases, $\mu_{m,S}>\mu_{m,N^\ast}>0$.

\subsection{London depth and two estimates that bracket it}
\label{subsec:london-bounds}

The London depth measures the spatial decay predicted by the local
field equation.
Keeping the first two terms of the condensed kernel,
$\mathcal K_S(k)\simeq\rho_s+\kappa_{m,S}k^2$
[Eq.~\eqref{eq:magnetic-gradient-coefficient}], makes the static
source-free equation for the vector potential local.  For $\kappa_{m,S}>0$
the solution that decays into the sample has the form
\begin{equation}
\begin{aligned}
\rho_s\mathcal A_y(x)-\kappa_{m,S}\partial_x^2\mathcal A_y(x)&=0,
\\
\mathcal A_y(x)\propto e^{-x/\lambda_{\mathrm L}},\qquad
\lambda_{\mathrm L}&=\sqrt{\frac{\kappa_{m,S}}{\rho_s}}
=\frac{1}{\sqrt{\mu_{m,S}\,\rho_s}},
\end{aligned}
\label{eq:local-london-field-equation}
\end{equation}
and the magnetic field $\mathcal F_{xy}=\partial_x\mathcal A_y$ decays over the
same length.  The last form is the London relation $\lambda^{-2}=\mu n_se^2/m$ with
$\rho_s$ in place of $n_se^2/m$. Section~\ref{subsec:screening-bracket}
bounds the error made by using this local equation in $D=4$.

\paragraph{Two estimates with opposite deviations.}
The profile $a_0$ fixes both coefficients in $\lambda_{\mathrm L}$.
Two simpler estimates replace one coefficient at a time. For the stiffness
we use the constant-profile value $\rho_s^{\mathrm{cp}}$. For the gradient
coefficient we use $\kappa_{m,N^\ast}$ from
Eq.~\eqref{eq:normal-state-gradient-temperature}. In $\lambda_{\mathrm L}^2=\kappa_{m,S}/\rho_s$, the first
replacement increases the denominator and the second increases the numerator.
They give the two sides of the bound
\begin{equation}
\sqrt{\frac{\kappa_{m,S}}{\rho_s^{\mathrm{cp}}}}
<\lambda_{\mathrm L}
<\sqrt{\frac{\kappa_{m,N^\ast}}{\rho_s}}.
\label{eq:london-separate-approximation-bounds}
\end{equation}
Both bounds use the same condensate and the same boundary photon coupling.

\paragraph{Both estimates together.}
The simplest estimate makes both replacements at once,
$\lambda_{\mathrm L}^2\approx\kappa_{m,N^\ast}/\rho_s^{\mathrm{cp}}$.  It
requires no transverse calculation at all: $\rho_s^{\mathrm{cp}}$ is an
integral of the background condensate, and $\kappa_{m,N^\ast}$ is known in
closed form.  Its deviation from $\lambda_{\mathrm L}$, however, has no
definite sign.  Dividing it by $\lambda_{\mathrm L}^2=\kappa_{m,S}/\rho_s$
gives
\begin{equation}
\frac{\kappa_{m,N^\ast}/\rho_s^{\mathrm{cp}}}{\lambda_{\mathrm L}^2}
=\frac{\kappa_{m,N^\ast}}{\kappa_{m,S}}\,
 \frac{\rho_s}{\rho_s^{\mathrm{cp}}}.
\label{eq:london-competing-approximation-errors}
\end{equation}
The combined estimate is too short when the relative overestimate of
the stiffness,
$(\rho_s^{\mathrm{cp}}-\rho_s)/\rho_s$, exceeds the relative change of the
gradient coefficient, $\Delta\chi_T^{\mathrm R}/\kappa_{m,S}$, and too long when the inequality reverses; equality gives the exact
London ratio.  At fixed matter background, of the four quantities in this
criterion only
$\kappa_{m,S}=e_R^{-2}-\chi_{T,S}^{\mathrm R}$ depends on the photon coupling,
and it grows with $e_R^{-2}$; a sufficiently weakly coupled photon therefore
makes the combined estimate too short.

Equation~\eqref{eq:london-separate-approximation-bounds} brackets the
London depth using one estimated coefficient at a time. Even with both
coefficients known exactly, $\lambda_{\mathrm L}$ is the decay length of
the quadratic approximation to $\mathcal K_S(k)$. We now ask how far
the decay length of the full theory can lie from this London value.

\Needspace{17\baselineskip}
\subsection{Screening length and the nonlocal correction to the London depth}
\label{subsec:screening-bracket}

For the $D=4$ Maxwell calculation below, the three radial problems
share the bulk equation and horizon regularity. Their conditions at
the conformal boundary $u=0$ give them different physical roles.

\paragraph{Prescribed potential (inhomogeneous Dirichlet).}
At given $k$, prescribe $\mathcal A_y(k)$ and solve for the profile per
unit potential, $a(0,z)=1$ (Section~\ref{subsec:normalized-profile}).
The boundary flux gives $\Pi_T^{\mathrm R}$, the induced matter
current per unit potential. This response supplies the coefficients
of the London approximation and the matter term in the full kernel.

\paragraph{Matter correlations (homogeneous Dirichlet).}
To locate poles of the matter response, set the transverse radial
profile's boundary value to zero, $\phi_n(0)=0$, and seek nonzero
regular modes by varying the spectral parameter $-z$. Each
mode carries boundary current at zero applied potential. The nearest
matter pole sets the longest current-correlation length $\ell_S$.

\paragraph{Photon screening (mixed boundary condition).}
With the boundary Maxwell action included, set the external driving
current to zero and let the boundary potential vary. The boundary
equation relates the radial flux to the boundary value through the
Maxwell term [Eq.~\eqref{eq:driven-boundary-Maxwell-equation}]. A
regular nonzero mode occurs at a zero of the full kernel, hence at
a photon propagator pole. The nearest pole determines
$\lambda_{\mathrm{scr}}$ [Eq.~\eqref{eq:exact-screening-zero}].

\paragraph{Maxwell photon in $D=4$.}
For a $(2+1)$-dimensional boundary, $\alpha=4\pi T/3$, $P=1-u^3$,
$w=1$ and $\mathcal M_4=1/(g_F^2\alpha)$. We take a boundary Maxwell
action with $e_R^{-2}\geq0$ in the contact convention of
Section~\ref{subsec:reference-scheme}. The $z=0$ Dirichlet solution
$a_0$ determines the matter part of the gradient coefficients:
\begin{equation}
\chi_{T,S}^{\mathrm R}=-\mathcal M_4\int_0^1\!a_0^2\,\mathrm du,
\qquad
e_R^{-2}<\kappa_{m,S}
=e_R^{-2}+\mathcal M_4\int_0^1\!a_0^2\,\mathrm du
<\kappa_{m,N^\ast}=e_R^{-2}+\mathcal M_4.
\label{eq:D4-positive-gradient}
\end{equation}
The bulk contribution to $\kappa_{m,S}$ keeps the gradient coefficient
positive even at $e_R^{-2}=0$. Both full kernels are positive for real
$k^2>0$.

\paragraph{Range of current correlations in the matter.}
For the homogeneous Dirichlet problem, the dimensionless eigenvalues
$\Lambda_n$ satisfy $-(P\phi_n')'+V\phi_n=\Lambda_n\phi_n$ with
$\phi_n(0)=0$ and regularity at the horizon. Each mode has nonzero
boundary flux and gives a pole of $\Pi_{T,S}^{\mathrm R}$ at
$k^2=-\alpha^2\Lambda_n$ (Appendix~\ref{appA:matter-poles}).
The lowest eigenvalue $\Lambda_1[V]$ sets the longest decay length
$\ell_S$ of static transverse current correlations in the condensed
matter. The same boundary problem with $V=0$ gives
$\Lambda_1^{(0)}$ and the reference length $\ell_{N^\ast}$. Both
lengths have mass dimension $-1$.
\begin{equation}
\ell_S=\frac{1}{\alpha\sqrt{\Lambda_1[V]}},
\qquad
\ell_{N^\ast}=\frac{1}{\alpha\sqrt{\Lambda_1^{(0)}}}
=\frac{3}{4\pi T\sqrt{\Lambda_1^{(0)}}},
\qquad
\Lambda_1^{(0)}\equiv\Lambda_1[0],
\label{eq:current-correlation-lengths}
\end{equation}
The nonnegative condensate mass raises the lowest radial eigenvalue,
so $\ell_{N^\ast}$ bounds $\ell_S$ from above at the same temperature.

\begin{theorem}[Screening-length bracket for a Maxwell photon in $D=4$]
\label{thm:screening-bracket}
Consider the finite-temperature $D=4$ probe background with a regular
nonzero condensate, and a boundary photon with Maxwell action only and
$e_R^{-2}\geq0$.  Then:
\begin{enumerate}
\item[(i)] All poles of the static transverse photon propagator
$1/\mathcal K_S$ lie on the negative real $k^2$ axis.  The
pole nearest to $k=0$, at $k^2=-\lambda_{\mathrm{scr}}^{-2}$, is simple and
has positive residue.
\item[(ii)] The screening length exceeds both the London depth and the
current-correlation length, but not their quadrature sum:
\begin{equation}
\max\{\lambda_{\mathrm L},\ell_S\}
<\lambda_{\mathrm{scr}}
\leq\sqrt{\lambda_{\mathrm L}^2+\ell_S^2}.
\label{eq:screening-length-bracket}
\end{equation}
\item[(iii)] The excess squared length obeys successively weaker but
simpler bounds:
\begin{equation}
0<\lambda_{\mathrm{scr}}^2-\lambda_{\mathrm L}^2
\leq\ell_S^2
\leq\ell_{N^\ast}^2
\leq\frac{\sqrt3}{16\pi T^2}.
\label{eq:screening-spectral-bracket}
\end{equation}
\end{enumerate}
\end{theorem}

\paragraph{Origin of the bounds.}
For the mixed photon problem, set $t=-k^2/\alpha^2>0$ and allow the
trial profile $b$ to vary at the conformal boundary. The parameter $t$
multiplies the boundary Maxwell term as well as the bulk mode,
so the Maxwell term contributes to the mode norm. The lowest photon eigenvalue is
the minimum of the radial energy divided by this norm, the Rayleigh
quotient
\[
\mathcal R_\beta[b]
=\frac{\displaystyle\int_0^1(P|b'|^2+V|b|^2)\,\mathrm du}
{\displaystyle\int_0^1|b|^2\,\mathrm du+\beta|b(0)|^2},
\qquad
\beta=\frac{e_R^{-2}}{\mathcal M_4}.
\]
The free variation at $u=0$ gives the mixed photon condition
$P(0)b'(0)+\beta t b(0)=0$ at stationarity. A regular mode
with nonzero boundary amplitude attains the minimum
$t_1=(\alpha\lambda_{\mathrm{scr}})^{-2}$ (Appendix~\ref{appA:screening-proof}).

The unit-source Dirichlet solution $a_0$ is one admissible profile in
this trial space. It gives $\mathcal R_\beta[a_0]=(\alpha\lambda_{\mathrm L})^{-2}$.
The interior equation for $a_0$ is at $t=0$, so the photon minimum
at $t_1>0$ is strictly lower. The exact mode therefore decays over
a longer distance than the London solution.

Restricting the same trial space to $b(0)=0$ removes the Maxwell
boundary term. The resulting homogeneous Dirichlet minimum
$\Lambda_1[V]=(\alpha\ell_S)^{-2}$ supplies the second lower bound
on the screening length.
For the upper bound, write $b=b(0)a_0+h$ with $h(0)=0$. The lowest
Dirichlet eigenvalue controls the energy cost of changing the profile
at fixed boundary value. The radial energy in the numerator obeys
$\mathcal Q[h]\geq\Lambda_1[V]\|h\|_2^2$, which limits how far the
quotient can fall below its London value. Through $\Lambda_1[V]$,
the matter length $\ell_S$ therefore bounds the increase in squared
screening length. Appendix~\ref{appA:screening-proof} gives the proof
and the pole properties.

\paragraph{A sharper bound with the photon weight retained.}
In Eq.~\eqref{eq:D4-positive-gradient}, the bulk matter contributes
$\mathcal M_4\int_0^1a_0^2\,\mathrm du$ to $\kappa_{m,S}$ and the boundary
Maxwell action contributes $e_R^{-2}$. In the Rayleigh denominator the
boundary weight increases the norm of $b(0)a_0$ alone. Only the bulk norm
contains an overlap between $b(0)a_0$ and $h$, since $h(0)=0$. The fraction
of the gradient coefficient supplied by the bulk in the reference contact
convention is
\begin{equation}
\eta\equiv\frac{\mathcal M_4\int_0^1a_0^2\,\mathrm du}{\kappa_{m,S}}
=\frac{\kappa_{m,S}-e_R^{-2}}{\kappa_{m,S}},
\qquad 0<\eta\leq1.
\label{eq:screening-bulk-fraction}
\end{equation}
The integral defines $\eta$ in the reference convention of
Section~\ref{subsec:reference-scheme}. Bounding the bulk overlap gives
\begin{equation}
\lambda_{\mathrm{scr}}^2\leq U_\eta
\equiv\frac{\lambda_{\mathrm L}^2+\ell_S^2+
\sqrt{(\lambda_{\mathrm L}^2-\ell_S^2)^2
+4\eta\lambda_{\mathrm L}^2\ell_S^2}}{2}
\leq\lambda_{\mathrm L}^2+\ell_S^2.
\label{eq:screening-refined-upper}
\end{equation}
For $e_R^{-2}>0$, $\eta<1$ and $U_\eta$ is strictly below
$\lambda_{\mathrm L}^2+\ell_S^2$. At $e_R^{-2}=0$ the two upper bounds
coincide. When $\lambda_{\mathrm L}$ and $\ell_S$ are well separated,
the larger length sets the leading screening scale.

\paragraph{Accuracy of the London approximation.}
The size of the correction is controlled by $\ell_S/\lambda_{\mathrm L}$.
When $\ell_S$ is unavailable, the reference eigenvalue
$\Lambda_1^{(0)}\simeq2.223398$ (Appendix~\ref{appA:illustration}) gives a
temperature-only bound on the excess squared length:
\begin{equation}
\lambda_{\mathrm{scr}}^2-\lambda_{\mathrm L}^2
\leq\ell_{N^\ast}^2
=\frac{9}{16\pi^2\Lambda_1^{(0)}T^2}
\simeq\left(\frac{0.1601}{T}\right)^2 .
\label{eq:screening-thermal-bound}
\end{equation}
In terms of the fractional increase over the London depth, this gives
\begin{equation}
0<\delta_{\mathrm L}\equiv\frac{\lambda_{\mathrm{scr}}}{\lambda_{\mathrm L}}-1
\leq\sqrt{1+\frac{\ell_S^2}{\lambda_{\mathrm L}^2}}-1
\leq\frac{\ell_S^2}{2\lambda_{\mathrm L}^2}
\leq\frac{\ell_{N^\ast}^2}{2\lambda_{\mathrm L}^2}.
\label{eq:screening-relative-error-bound}
\end{equation}
Thus $T\lambda_{\mathrm L}\geq1.14$ suffices for a correction below one
percent. At fixed matter background, $\lambda_{\mathrm L}^2=\kappa_{m,S}/\rho_s$
grows as the photon coupling is weakened, so the fractional correction
becomes small.

\paragraph{Field of a line current.}
For an infinite homogeneous sample, a line current
$\mathcal J_y(x)=J\delta(x)$ excites the leading pole.  Denote its residue
in the $k^2$ variable by $R_1>0$ (mass dimension one), as given in
Eq.~\eqref{eq:screening-positive-residue}.  Its far-field contribution is
\begin{equation}
\mathcal A_y(x)\sim\frac{JR_1\lambda_{\mathrm{scr}}}{2}
 e^{-|x|/\lambda_{\mathrm{scr}}},
\qquad
\mathcal F_{xy}(x)\sim-\frac{JR_1}{2}\operatorname{sgn}(x)
 e^{-|x|/\lambda_{\mathrm{scr}}}.
\label{eq:screening-line-current}
\end{equation}
The leading magnetic field has the London sign on each side of the source
and no damped spatial oscillation.  A general source can suppress this mode
if its Fourier transform vanishes at the pole.  A sample with a surface requires its own boundary conditions.

\paragraph{Scope and numerical example.}
The bracket applies to the Maxwell photon on the $(2+1)$-dimensional
boundary. The matter length $\ell_S$ governs transverse current
correlations before gauging. The scalar coherence length does not enter
the bound. For $D\geq5$ or with higher-derivative photon terms, the pole
analysis must be carried out separately.

Table~\ref{tab:screening-check} compares the London depth with the decay
length obtained from the leading pole of the full photon propagator for
the same matter background and photon coupling. The exact length exceeds
the London depth by $1.76\%$. Retaining the boundary photon weight gives
an upper bound of $2.91\%$ on this increase, compared with $7.68\%$ from
the quadrature bound. Appendix~\ref{appA:illustration} gives the numerical
checks and the estimates that use the reference spectrum and temperature.

\begin{table}[!htbp]
\centering
\begin{tabular}{ccccc}
\hline
$\alpha\lambda_{\mathrm L}$ & $\alpha\ell_S$ & $\alpha\lambda_{\mathrm{scr}}$ &
$\alpha\sqrt{U_\eta}$ & $\alpha\sqrt{\lambda_{\mathrm L}^2+\ell_S^2}$\\
\hline
1.2042 & 0.4810 & 1.2254 & 1.2392 & 1.2967\\
\hline
\end{tabular}
\caption{London depth, transverse current-correlation length, exact
screening length, and two upper bounds on the screening length.
The background is a source-free $D=4$ condensate with $m^2L^2=-2$,
$L=g_F=q=1$, $\mathcal J^t=1$ and $T/T_{\mathrm c}\simeq0.796$.
The Maxwell photon has $T_{\mathrm c}e_R^{-2}=0.2612676$ in the reference
convention, giving $\eta\simeq0.3327$. Lengths are in units of $1/\alpha$.}
\label{tab:screening-check}
\end{table}

\Needspace{8\baselineskip}

\subsection{Response at finite wavelength}
\label{subsec:finite-momentum-envelope}

At real $k$ we solve the prescribed-potential Dirichlet problem on
both $S$ and $N^\ast$. Both profiles have unit boundary value and
multiply the same physical Fourier amplitude $\mathcal A_y(k)$.
Their kernel difference $\Delta\mathcal K(k)$
gives the current $\Delta\mathcal J_y(k)=-\Delta\mathcal K(k)\mathcal A_y(k)$
and the quadratic field-energy cost
$\tfrac12\Delta\mathcal K(k)|\mathcal A_y(k)|^2$ added by condensation.
The stiffness fixes its value at $k=0$, and the susceptibility difference
in Eq.~\eqref{eq:magnetic-gradient-phase-inequality} fixes its initial
decrease, $\Delta\mathcal K(k)=\rho_s-\Delta\chi_T^{\mathrm R}k^2+O(k^4)$.
The exact difference is positive at every finite real wave number:
\begin{equation}
\Delta\mathcal K(k)
\equiv\mathcal K_S(k)-\mathcal K_{N^\ast}(k)>0,
\qquad k^2\geq0.
\label{eq:exact-electromagnetic-kernel-ordering}
\end{equation}
The common photon action and counterterms cancel. What remains is the
radial overlap of the two transverse profiles weighted by the
condensate term $V$ [Eq.~\eqref{eq:two-profile-kernel-difference}].
At fixed boundary amplitude, both profiles decrease in the interior
as $k^2$ grows, so shorter wavelengths have a smaller overlap with
the condensate.

\paragraph{Range of the nonlocal condensate response.}
A local London current samples the vector potential at one point.
The added current here samples a neighborhood. For a potential varying
along $x$, the position-space kernel $\Delta\mathcal K(x)$ is a
positive superposition of centered Gaussians
(Appendix~\ref{subsec:exact-kernel-ordering}). The current therefore responds to a weighted
spatial average of the potential:
\begin{equation}
\begin{aligned}
\Delta\mathcal J_y(x)
&=-\int\!\mathrm dx'\,\Delta\mathcal K(x-x')\,\mathcal A_y(x'),
\\
\Delta\mathcal K(x)&>0\quad(x\ne0),
\qquad
\int\!\mathrm dx\,\Delta\mathcal K(x)=\rho_s,
\\
2\ell_{\mathrm{nl}}^2
&=\frac{1}{\rho_s}\int\!\mathrm dx\,x^2\,\Delta\mathcal K(x),
\qquad
\ell_{\mathrm{nl}}^2\equiv\frac{\Delta\chi_T^{\mathrm R}}{\rho_s}.
\end{aligned}
\label{eq:nonlocal-kernel-real-space}
\end{equation}
The stiffness fixes the total weight, and the susceptibility change fixes
the second moment. Thus $k\ell_{\mathrm{nl}}\ll1$ probes nearly the full
stiffness. The length $\ell_S$ in the screening bracket comes from the
pole of the condensed matter correlator before gauging. The length
$\ell_{\mathrm{nl}}$ measures the spread of the current added by
condensation.

\begin{figure}[!htbp]
\centering{\includegraphics[width=15cm]{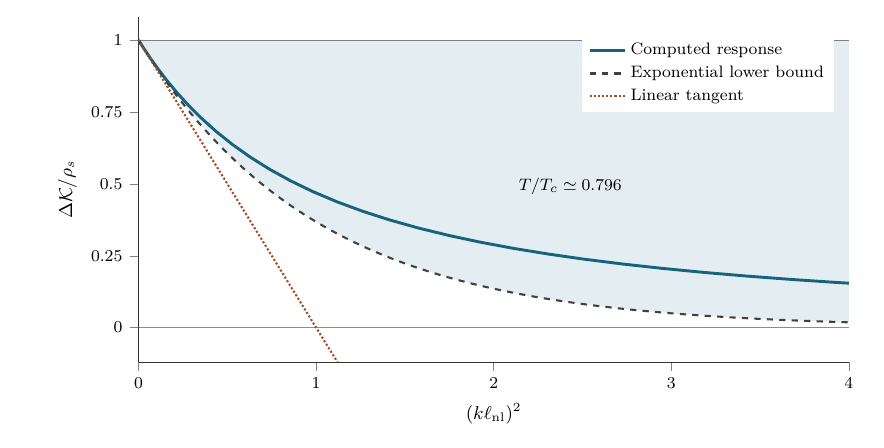}}
\caption{The envelope of Eq.~\eqref{eq:phase-difference-exponential-bound}
on one solved background: probe $D=4$ model with $m^2L^2=-2$,
$L=g_F=q=1$, source-free standard quantization and fixed physical density
$\mathcal J^t=1$, at $T/T_{\mathrm c}\simeq0.796$. The horizontal axis gives
$(k\ell_{\mathrm{nl}})^2=k^2\Delta\chi_T^{\mathrm R}/\rho_s$.
The solid curve shows the computed response. The dashed curve gives
the exponential lower bound, and the dotted tangent crosses zero at
$k\ell_{\mathrm{nl}}=1$. Shading marks the allowed interval.
Numerical controls are given in Appendix~\ref{appA:illustration}.}
\label{fig:response-envelope}
\end{figure}

\paragraph{Envelope.}
Under the matched-branch assumptions of Theorem~\ref{thm:condensate-kernel-ordering},
the following bounds hold at real momentum in every bulk dimension
$D\geq4$. The weight and second moment of the kernel difference bound
the added current and its energy cost at fixed potential.
\begin{equation}
\rho_s\,e^{-k^2\ell_{\mathrm{nl}}^2}
\leq\Delta\mathcal K(k)
\leq\rho_s,
\qquad k^2\geq0.
\label{eq:phase-difference-exponential-bound}
\end{equation}
The upper bound is the local stiffness value. A single Gaussian with
the same weight and second moment gives the lower bound by convexity
(Appendix~\ref{subsec:exact-kernel-ordering}). At
$k\ell_{\mathrm{nl}}=1$, where the two-term gradient expansion crosses
zero, the added current amplitude and energy per mode still retain
at least $1/e$ of their local stiffness values. Figure~\ref{fig:response-envelope}
shows this comparison for the matter background of
Table~\ref{tab:screening-check}. The curve is independent of the
photon coupling used to locate the pole in that table.

\paragraph{Connection to the transition.}
The kernel difference measures the change in static transverse curvature
of the free energy at a fixed temperature. The uniform condensation
free energy compares the two branches at zero applied potential in
the same thermodynamic ensemble.
In Eq.~\eqref{eq:two-profile-kernel-difference} the weight is
$V\propto|\psi|^2$, so the additional curvature vanishes as the
condensate goes to zero at a continuous transition.

%% file: section-5.tex

\section{Conclusions and outlook}
\label{sec:discussion}

We renormalized the transverse response at prescribed boundary
potential and added the boundary Maxwell action to obtain the photon
kernel. At order $k^2$, the condensate contribution is finite. The
common bulk Maxwell term is ultraviolet finite in $D=4$, logarithmically
divergent in $D=5$, and power-divergent for $D>5$. Matched shifts of the
matter contact term and inverse photon coupling leave the kernel and
$\kappa_m=e_R^{-2}-\chi_T^{\mathrm R}$ invariant. In our convention,
$\kappa_{m,N^\ast}$ in $D=5$ equals the inverse running coupling at
$\pi T$. For $D>5$ the photon theory requires a cutoff and
higher-derivative terms.

The local coefficients give $\lambda_{\mathrm L}^2=\kappa_{m,S}/\rho_s$
for $\kappa_{m,S}>0$. The unit-source Dirichlet solution $a_0$ determines
$\rho_s$ by minimizing the radial energy at fixed boundary potential.
Replacing one coefficient at a time gives opposite bounds on the
London depth. The constant-profile stiffness gives the lower bound,
and the uncondensed gradient coefficient gives the upper bound.

For the $D=4$ Maxwell photon, $a_0$ gives the London value of the photon
Rayleigh quotient. Free variation of the boundary value selects the
mixed photon mode and locates the nearest kernel zero. The homogeneous
Dirichlet spectrum controls the cost of changing the profile at fixed
boundary value, so $\ell_S$ bounds the increase in squared length. The boundary Maxwell weight sharpens the bound to
$2.91\%$ for the $1.76\%$ increase in Table~\ref{tab:screening-check}.
The simple pole has positive residue and gives a nonoscillatory far
field for a line current in an infinite homogeneous sample.

At fixed potential and real momentum, the matched-branch difference
cancels the common photon and contact terms. The stiffness fixes the
total weight of the added current, and $\Delta\chi_T^{\mathrm R}$
fixes its spatial spread through
$\ell_{\mathrm{nl}}^2=\Delta\chi_T^{\mathrm R}/\rho_s$.
For every bulk $D\geq4$, these two quantities give the finite-wavelength
energy bounds of Eq.~\eqref{eq:phase-difference-exponential-bound},
including where the two-term gradient expansion loses accuracy.

The results assume source-free standard quantization, a decoupled probe
sector and rigid neutralizing charge. Extending the bounds to a backreacted
geometry requires control of the coupled gauge and metric perturbations
\cite{Yin:2016transverse}. The screening proof uses a boundary Maxwell photon
in $(2+1)$ dimensions. Thin films coupled to a three-dimensional photon use
a different electromagnetic kernel.

Our next step is to track the screening pole numerically alongside
$\ell_S$ and $\ell_{\mathrm{nl}}$ as temperature and photon coupling
vary. We will use the matching conditions of
Appendix~\ref{appB:cutoff-cancellation} to see how screening changes with
dimension and where the London estimate stays accurate. In a separate
study, we will focus on bulk $D=5$, where the running photon coupling
enters the pole calculation. We will also compare the finite-momentum
condensate contribution to the transverse matter response with that of
a clean BCS superconductor in three spatial dimensions, after matching
the stiffness and the leading nonlocal scale.

%% file: Appendix-A.tex

\section{Supporting derivations}
\label{app:variational-response}

Three radial boundary-value problems enter the proofs. The
inhomogeneous Dirichlet problem at prescribed potential gives the matter
response and the kernel difference at real momentum
(Appendices~\ref{appA:quadratic-functional}--\ref{subsec:exact-kernel-ordering}).
The homogeneous Dirichlet problem gives the matter poles. Free
boundary variation produces the mixed photon condition and the
screening pole. Appendix~\ref{appA:screening-proof} relates the two
spectra through the screening bounds.
Appendix~\ref{appA:illustration} gives the numerical checks for
Table~\ref{tab:screening-check} and Figure~\ref{fig:response-envelope}.

\subsection{Radial energy and the signs of the profile}
\label{appA:quadratic-functional}
\label{subsec:cutoff-dtn}
\label{appA:response-theorem-proof}
\label{appA:zero-mode-bounds}

We first impose the prescribed-potential Dirichlet condition at
$u=\epsilon$. The resulting minimum
gives Eq.~\eqref{eq:stiffness-variational-principle} at zero momentum.
Uniform bounds on the momentum derivatives then let
Appendix~\ref{subsec:exact-kernel-ordering} remove the cutoff at finite
wavelength.

\paragraph{Cutoff normalization.}
Write $a(u,z)=a_0(u)+z\,a_2(u)+O(z^2)$ for the solution with unit
asymptotic source. To compare the three response coefficients in
Section~\ref{subsec:regulated-generating-functional}, we need the rates
at which $a_0(\epsilon)$ approaches one and $a_2(\epsilon)$ approaches zero.
The near-boundary expansion gives
\begin{equation}
a_0(\epsilon)=1+O(\epsilon^{D-3}),
\qquad
a_2(\epsilon)=
\begin{cases}
O(\epsilon),&D=4,\\
O(\epsilon^2\ln\epsilon),&D=5,\\
O(\epsilon^2),&D>5,
\end{cases}
\label{eq:appA-cutoff-asymptotics}
\end{equation}
Multiplying or dividing $\widehat\Pi_T$ by $a(\epsilon,z)$ changes the
constant term by $o(1)$ because the zero-momentum flux is finite. At order
$z$, the factor $a_2(\epsilon)$ multiplies that finite flux, while
$a_0(\epsilon)-1$ multiplies a coefficient that grows at most as
$1+\int_\epsilon^1 w(u)\,\mathrm du$ by Eq.~\eqref{eq:exact-response-kernel}.
Both products vanish, including for $D>5$, where
$\epsilon^{D-3}\epsilon^{5-D}=\epsilon^2$. This proves agreement of the
divergent and finite coefficients through $O(k^2)$.

For the variational argument we prescribe the potential at the cutoff.
The static field energy is minus the Lorentzian matter action per unit
time, so its kernel for unit cutoff potential is
\begin{equation}
\mathcal D_\epsilon(z)\equiv\frac{\Pi(\epsilon,k)}{a(\epsilon,z)}
=-\mathcal N_DP(\epsilon)\,a_\epsilon'(\epsilon,z),
\qquad
a_\epsilon(u,z)\equiv\frac{a(u,z)}{a(\epsilon,z)},
\label{eq:cutoff-dtn-definition}
\end{equation}
Here $a_\epsilon(\epsilon,z)=1$. The boundary derivative in
Eq.~\eqref{eq:cutoff-dtn-definition} therefore gives the energy response
for the same boundary value imposed on the trial profiles below.

\paragraph{Energy minimum.}
For $z\geq0$ and a finite-energy trial profile $b$ with $b(\epsilon)=1$,
define $\mathcal E_{z,\epsilon}[b]=\mathcal N_D\int_\epsilon^1\mathrm du\,
[P(b')^2+(V+zw)b^2]$. For a cutoff potential of amplitude
$\mathcal A_y^{(\epsilon)}$, the field energy is
$\tfrac12\int\frac{\mathrm d^nk}{(2\pi)^n}|\mathcal A_y^{(\epsilon)}|^2
\mathcal E_{z,\epsilon}[b]$.
Multiplying the radial equation by $a_\epsilon$ and
integrating by parts gives $\mathcal E_{z,\epsilon}[a_\epsilon]=\mathcal D_\epsilon(z)$,
since the horizon term vanishes. The prescribed cutoff value restricts
the variation to $b=a_\epsilon+\xi$ with $\xi(\epsilon)=0$, so the
terms linear in $\xi$ cancel:
\begin{equation}
\mathcal E_{z,\epsilon}[a_\epsilon+\xi]-\mathcal E_{z,\epsilon}[a_\epsilon]
=\mathcal N_D\int_\epsilon^1\!\mathrm du\,
\bigl[P(\xi')^2+(V+zw)\xi^2\bigr]\geq0,
\label{eq:cutoff-energy-excess-identity}
\end{equation}
with equality only for $\xi=0$.  Hence
$\mathcal D_\epsilon(z)=\min_{b(\epsilon)=1}\mathcal E_{z,\epsilon}[b]$, attained
only at $b=a_\epsilon$.  At $z=0$ and $\epsilon\to0$ this is
Eq.~\eqref{eq:stiffness-variational-principle}.

\paragraph{Signs of the profile.}
Next we show that the profile is positive and that it decreases as the
momentum grows.  Multiplying the radial equation by $a_\epsilon^-\equiv\max\{-a_\epsilon,0\}$ and
integrating by parts gives
$\int_\epsilon^1[P((a_\epsilon^-)')^2+(V+zw)(a_\epsilon^-)^2]=0$, so
$a_\epsilon\geq0$; the strong maximum principle and uniqueness give
$a_\epsilon>0$ on $\epsilon<u\leq1$.  To extend this argument to derivatives
with respect to $z$, let $\mathcal H_z\equiv-(P\partial_u)'+V+zw$.  Set $b_m=(-1)^m\partial_z^ma_\epsilon$, so $b_0(\epsilon)=1$.
For $m\geq1$, differentiating the radial equation and the unit cutoff
condition gives $\mathcal H_zb_m=mw\,b_{m-1}$ and $b_m(\epsilon)=0$,
with regular horizon flux.
The same argument and induction on $m$ give
\begin{equation}
(-1)^m\partial_z^m a_\epsilon(u,z)>0,
\qquad
\epsilon<u\leq1,\quad z\geq0,\quad m=0,1,2,\ldots .
\label{eq:cutoff-complete-monotonicity}
\end{equation}
At each interior depth $a_\epsilon(u,z)$ is completely monotone in
$z$. In particular, at fixed cutoff amplitude, a shorter boundary
wavelength lowers the interior profile.

\paragraph{Control at the boundary.}
The statements so far hold at a fixed cutoff.  To take $\epsilon\to0$ we need
bounds that do not depend on $\epsilon$.  They follow from the comparison
function
\begin{equation}
B_\epsilon(u)=\int_\epsilon^u\!\frac{\mathrm ds}{P(s)}\int_s^1\!\mathrm dv\,w(v),
\qquad
\mathfrak C_D=\int_0^1\!\frac{\mathrm ds}{P(s)}\int_s^1\!\mathrm dv\,w(v)<\infty.
\label{eq:appA-Green-majorant}
\end{equation}
The outer integrand is $O(1)$, $O(s|\ln s|)$ and $O(s)$ near $s=0$ for $D=4$,
$D=5$ and $D>5$, and tends to $1/(D-1)$ at the horizon, so
$0\leq B_\epsilon\leq\mathfrak C_D$; in $D=4$,
$\mathfrak C_4=\pi/(3\sqrt3)$.  The constant function one is a supersolution for $a_\epsilon$, so
$0<a_\epsilon\leq1$. Since $\mathcal H_zB_\epsilon\geq w$,
$m\,(\sup b_{m-1})\,B_\epsilon$ is a supersolution for $b_m$.
Induction gives
\begin{equation}
0\leq(-1)^m\partial_z^ma_\epsilon(u,z)\leq m!\,\mathfrak C_D^m
\label{eq:appA-uniform-profile-derivatives}
\end{equation}
on both branches. For each $u>0$, $a_\epsilon(u,z)=a(u,z)/a(\epsilon,z)$
converges to $a(u,z)$. On compact intervals of $z\geq0$,
Eq.~\eqref{eq:appA-uniform-profile-derivatives} gives uniform bounds
and equicontinuity for each momentum derivative. Compactness and
uniqueness of the limit therefore give convergence of the derivatives
as well. The product rule bounds
the $m$th derivative of $a_{S,\epsilon}a_{N^\ast,\epsilon}$ by
$(m+1)!\,\mathfrak C_D^m$. As $V=O(u^{1+2\nu})$ is integrable, this
bound permits differentiation under the integral in
Eq.~\eqref{eq:two-profile-kernel-difference} and passage to the boundary
limit. The same comparison function bounds the reference inverse operator
used for the thermal estimate in Appendix~\ref{appA:screening-proof}.

\paragraph{Zero-momentum profile.}
At $k=0$ the radial equation can be integrated once, which proves the bounds
on $a_0$ used throughout Section~\ref{sec:exact-response-theorem}.  Integrating
from $u$ to the horizon gives
\begin{equation}
-P(u)a_0'(u)=\int_u^1\!\mathrm dv\,V(v)a_0(v)\geq0,
\label{eq:a0-flux-identity}
\end{equation}
so $a_0'\leq0$ and, with $a_0(0)=1$, $0<a_0\leq1$.  For $V\not\equiv0$,
$a_0=1$ at an interior point would be an interior maximum, which the strong
maximum principle excludes unless $a_0$ is constant; a constant cannot solve
the equation.  Hence $a_0<1$ for $0<u\leq1$, which proves
Eq.~\eqref{eq:a0-bound}.

\subsection{Zero-momentum formula for the gradient coefficient}
\label{appA:zero-mode-reduction}

Differentiate the fixed-potential Dirichlet problem at $z=0$.
The coefficient $a_2$ obeys $(Pa_2')'-Va_2=wa_0$ with regular
horizon flux. Its boundary value is zero because $a(0,z)=1$
is independent of $z$.
Multiply this equation by $a_0$ and subtract $a_2$ times the equation
for $a_0$. The terms containing $V$ cancel. With
$\pi_m\equiv-\mathcal N_DPa_m'$ for $m=0,2$, the resulting Wronskian
$\Omega=a_0\pi_2-a_2\pi_0$ obeys $\Omega'=-\mathcal N_Dwa_0^2$.
Its horizon value is zero, so
\begin{equation}
a_0(u)\pi_2(u)-a_2(u)\pi_0(u)
=\mathcal N_D\int_u^1\!\mathrm dv\,w(v)a_0^2(v).
\label{eq:appA-zero-mode-Wronskian}
\end{equation}
At $u=\epsilon$, Eq.~\eqref{eq:appA-cutoff-asymptotics} and the finiteness of
$\pi_0(\epsilon)\to\rho_s$ leave
$\pi_2(\epsilon)=\mathcal N_D\int_\epsilon^1wa_0^2+o(1)$.  Since the outward
response is $\widehat\Pi_T=-\pi_0-z\pi_2+O(z^2)$ and $z=k^2/\alpha^2$, this is
Eq.~\eqref{eq:chiT-zero-mode-representation}. Equivalently,
$a_2/a_0=-\int_0^u\mathrm ds\,(Pa_0^2)^{-1}\int_s^1wa_0^2<0$: the $O(k^2)$
correction lowers the profile at every depth. Subtracting the $a_0=1$
contribution gives Eq.~\eqref{eq:zero-mode-physical-weights}.

\subsection{Matched kernel ordering}
\label{subsec:exact-kernel-ordering}

Section~\ref{subsec:finite-momentum-envelope} asks how much of the
zero-momentum stiffness survives at finite wavelength. We compare
the matched backgrounds of Section~\ref{subsec:bulk-background}
at fixed temperature. At each real $k$ we impose equal Dirichlet
data for the boundary potential. The radial operators share $\alpha$,
$P$ and $w$ and differ by the condensate term $V$. We assume $D\geq4$,
$0<T<T_{\mathrm c}$, source-free standard quantization ($\nu>0$) and
a regular condensate with $V\not\equiv0$. Write $\Delta\mathcal D(z)$
for the limit of $\mathcal D_{S,\epsilon}(z)-\mathcal D_{N^\ast,\epsilon}(z)$.
The proof identifies this limit with $\Delta\mathcal K(k)$ at
$z=k^2/\alpha^2$ and extracts the two moments that control the envelope.

\Needspace{10\baselineskip}
\begin{theorem}[Condensate-induced kernel ordering]
\label{thm:condensate-kernel-ordering}
Under these assumptions, Eq.~\eqref{eq:exact-electromagnetic-kernel-ordering}
holds and, for every $k^2\geq0$,
\begin{equation}
(-1)^m\partial_{(k^2)}^m\Delta\mathcal K(k)>0,
\qquad m=0,1,2,\ldots .
\label{eq:physical-kernel-complete-monotonicity}
\end{equation}
Equivalently,
\begin{equation}
\begin{aligned}
\Delta\mathcal D(z)&=\int_{[0,\infty)}e^{-zs}\,\mathrm d\sigma(s),
\qquad
\mathrm d\sigma(s)\geq0,
\\
M_m&\equiv(-1)^m\Delta\mathcal D^{(m)}(0)=\int_{[0,\infty)}s^m\,\mathrm d\sigma(s)<\infty,
\end{aligned}
\label{eq:main-phase-positive-measure}
\end{equation}
and the first two moments are
\begin{equation}
0<M_0=\rho_s<\infty,
\qquad
0<M_1=\alpha^2\Delta\chi_T^{\mathrm R}<\infty.
\label{eq:main-phase-first-two-moments}
\end{equation}
\end{theorem}

\begin{proof}
At the cutoff both regular profiles equal one. Multiply the equation
for $a_{S,\epsilon}$ by $a_{N^\ast,\epsilon}$ and subtract the reference
equation multiplied by $a_{S,\epsilon}$. The common momentum term
cancels, leaving
\begin{equation}
\frac{\mathrm d}{\mathrm du}
\Bigl[P\bigl(a_{N^\ast,\epsilon}a_{S,\epsilon}'-a_{S,\epsilon}a_{N^\ast,\epsilon}'\bigr)\Bigr]
=V\,a_{S,\epsilon}a_{N^\ast,\epsilon}.
\label{eq:two-profile-Wronskian}
\end{equation}
The horizon term vanishes and both profiles equal one at the cutoff, so
integration and the boundary limit give
\begin{equation}
\Delta\mathcal D(z)=\mathcal N_D\int_0^1\!\mathrm du\,V\,a_Sa_{N^\ast}>0.
\label{eq:two-profile-kernel-difference}
\end{equation}
To hold the asymptotic source fixed, multiply each cutoff kernel by
$a_X(\epsilon,z)^2$. The factor $a_S^2\to1$ multiplies the finite cutoff
difference. The remaining term $(a_S^2-a_{N^\ast}^2)\mathcal D_{N^\ast,\epsilon}$
vanishes because the common source terms give
$a_S^2-a_{N^\ast}^2=O(\epsilon^{D-3})$ and the reference kernel grows at
most as $1+\int_\epsilon^1w(u)\,\mathrm du$. With the common local
subtractions and photon action canceled,
$\Delta\mathcal K(k)=\Delta\mathcal D(k^2/\alpha^2)$.

The radial overlap also controls the momentum dependence.
The cutoff limit preserves the weak derivative signs of
Eq.~\eqref{eq:cutoff-complete-monotonicity}. They are strict in the
interior by the derivative recursion. For $m\geq1$ the source
$mw\,b_{m-1}$ is positive there by induction from $a>0$.
Leibniz's rule therefore writes every signed derivative of the product
as a sum of positive terms, and
Eq.~\eqref{eq:appA-uniform-profile-derivatives} bounds them uniformly,
including at $z=0$.  Integration against $V\geq0$, $V\not\equiv0$, gives strict
complete monotonicity and finite moments, and the
Hausdorff--Bernstein--Widder theorem \cite{Schilling:2012Bernstein} gives the
positive representation.
At $z=0$, $a_{N^\ast}=1$
and Eq.~\eqref{eq:two-profile-kernel-difference} reduces to
$\mathcal N_D\int Va_0=\rho_s$.  At order $k^2$ the common photon coefficient
cancels, so $\partial_{k^2}\Delta\mathcal K(0)=-\Delta\chi_T^{\mathrm R}$,
i.e.\ $M_1=\alpha^2\Delta\chi_T^{\mathrm R}$.
\end{proof}

\paragraph{Position-space kernel and its range.}
The positive measure has no atom at $s=0$.  To see this, each profile
$a(u,z)$ decreases to a nonnegative limit as $z\to\infty$.  For a smooth
$\varphi$ supported inside $(0,1)$, the radial equation implies
$\int wa\varphi=z^{-1}\int a[(P\varphi')'-V\varphi]\to0$.
Since $0<a\leq1$, dominated convergence gives a zero limit almost everywhere
in the interior.  Integrability of $V$ then gives
$\Delta\mathcal D(z)=\mathcal N_D\int Va_Sa_{N^\ast}\to0$.
This limit is precisely the mass at $s=0$, which therefore vanishes.
For a source varying along $x$, one-dimensional Fourier inversion gives
\begin{equation}
\Delta\mathcal K(x)=\int_{(0,\infty)}
\frac{\alpha}{\sqrt{4\pi s}}
\exp\!\left(-\frac{\alpha^2x^2}{4s}\right)\,\mathrm d\sigma(s).
\label{eq:appA-Gaussian-position-kernel}
\end{equation}
For $x\ne0$ the Gaussian is bounded as a function of $s$, so the finite
measure gives a finite positive kernel, even and decreasing with $|x|$.
It may have an integrable singularity at zero.  Integration over $x$ gives
mass $M_0=\rho_s$ and second moment $2M_1/\alpha^2$, proving
Eq.~\eqref{eq:nonlocal-kernel-real-space}.  The parameter $s$ is
dimensionless, not a physical time.  Finite ordinary moments do not ensure
convergence of the representation at negative $z$; the screening proof
below does not use such a continuation.

\paragraph{Consequences.}
\label{appA:positive-measure}
The theorem has several consequences beyond the envelope used in
Section~\ref{subsec:finite-momentum-envelope}.  For any nonzero transverse
pattern with finite energy, the field-energy
difference $\Delta\Gamma_{\mathrm{eff}}^{\mathrm R(2)}=\frac12\int\frac{\mathrm d^nk}{(2\pi)^n}
\mathcal A_i(-k)P_{ij}^T\Delta\mathcal K\mathcal A_j(k)$ is positive.
Where both full kernels are positive, $0<1/\mathcal K_S<1/\mathcal K_{N^\ast}$
for $k^2>0$: each Fourier component of a fixed current produces a smaller
field on $S$, and the Gaussian transverse covariances are ordered in the same
way.

To obtain the envelope, normalize the positive measure by its weight
$\rho_s$. Then $\Delta\mathcal D(z)=\rho_s\langle e^{-zs}\rangle$ and
$\langle s\rangle=M_1/M_0=\alpha^2\ell_{\mathrm{nl}}^2$. For $z\geq0$
the average is at most one, and Jensen's inequality gives
$\langle e^{-zs}\rangle\geq e^{-z\langle s\rangle}$. These are the
two bounds in Eq.~\eqref{eq:phase-difference-exponential-bound}.  The tangent bound
$\rho_s-\Delta\chi_T^{\mathrm R}k^2\leq\Delta\mathcal K$ is weaker
and becomes negative for $k^2>\rho_s/\Delta\chi_T^{\mathrm R}$.  The
Cauchy--Schwarz inequality gives $M_m^2\leq M_{m-1}M_{m+1}$; in particular the
$k^4$ coefficient of $\Delta\mathcal K$, $M_2/(2\alpha^4)$, is at
least $(\Delta\chi_T^{\mathrm R})^2/(2\rho_s)$, a check on numerical extraction
of gradient coefficients.  Finally, the same two-profile argument applies to any
ordered potentials $V_1\geq V_2$ with common $P$, $w$ and falloff; the
identification $M_0=\rho_s$ uses $V_2=0$.

\subsection{Proof of the screening bracket}
\label{appA:screening-proof}

At imaginary momentum the boundary photon contributes to the norm of
the radial mode. Its lowest eigenvalue fixes the longest screening
length in Theorem~\ref{thm:screening-bracket}. Throughout, $D=4$, $P=1-u^3$, $w=1$ and $V\geq0$ is continuous and nonzero.
Write $\widehat{\mathcal K}_S(z)\equiv\mathcal K_S(k^2=\alpha^2z)$ and
$\beta\equiv\alpha^2e_R^{-2}/\mathcal N_4\geq0$; both $z$ and $\beta$ are
dimensionless. At $z=-t$, the photon mode obeys $-(Pb')'+Vb=tb$.
With zero external current, Eq.~\eqref{eq:driven-boundary-Maxwell-equation}
gives $P(0)b'(0)+\beta t b(0)=0$. The eigenvalue thus enters the boundary
equation for $\beta>0$. At $\beta=0$ the condition becomes zero
boundary flux.

\paragraph{Trial space and boundary variation.}
Let $b$ be locally absolutely continuous with
$\int_0^1(|b|^2+P|b'|^2)\,\mathrm du<\infty$.  The trace $b(0)$ exists
because $P$ is bounded away from zero near the boundary.  Define
$\mathcal Q[b]\equiv\int_0^1[P|b'|^2+V|b|^2]$ and
$\|b\|_\beta^2\equiv\int_0^1|b|^2+\beta|b(0)|^2$.
There is no fixed boundary amplitude in this trial space.
Varying $\mathcal Q[b]-t\|b\|_\beta^2$ gives the bulk equation and the
lower-end term $-[P(0)b'(0)+\beta t b(0)]\delta b(0)$ in the real case.
The trial space thus allows arbitrary boundary values. Its stationary
profiles obey the mixed photon condition.  The lowest eigenvalue is
\begin{equation}
t_1=\min_{b\ne0}\frac{\mathcal Q[b]}{\|b\|_\beta^2},
\qquad
t_1=(\alpha\lambda_{\mathrm{scr}})^{-2}.
\label{eq:screening-Rayleigh}
\end{equation}
The Maxwell term supplies a boundary weight in the denominator after
continuation to negative momentum; it remains a positive gradient energy
at real momentum \cite{Fulton:1977boundary,Fulton:1980singular}.

\paragraph{Attainment and regularity.}
Because $P$ vanishes at the horizon, we first check whether trial
profiles can lower the quotient by concentrating there. With
$\|b\|_\beta=1$ and bounded $\mathcal Q[b]$, weighted Cauchy--Schwarz
and $P\sim3(1-u)$ give
$\int_{1-\delta}^1 |b|^2\,\mathrm du\leq C\delta(1+|\log\delta|)$
uniformly. The horizon layer thus carries a vanishing fraction of the
norm. Away from it, the gradient term controls the profiles and their
boundary traces, including the photon coordinate $\sqrt\beta\,b(0)$
when $\beta>0$. This gives compact embedding of the closed form domain
in the photon norm, a discrete spectrum, and an attained minimum.

The minimizing mode $b_1$ satisfies the mixed photon condition and
$Pb'\to0$ at the horizon. The logarithmic horizon solution has
infinite radial energy. Zero energy would require a constant profile
vanishing where $V>0$, so the lowest eigenvalue is positive. The
ground mode can be chosen positive by the one-dimensional maximum
principle. Its boundary value is nonzero, since the mixed condition
would otherwise give $b'(0)=0$ and hence the trivial solution. The
boundary value fixes the derivative through the mixed condition, so
the mode is simple and couples to a transverse boundary current.

\paragraph{Dirichlet spectrum and matter poles.}
\label{appA:matter-poles}
The ungauged matter modes have
$\phi_n(0)=0$ and a regular horizon. Compactness on this subspace
gives the discrete spectrum of the self-adjoint Dirichlet operator
$H_D=-(P\partial_u)'+V$, with real eigenfunctions
$H_D\phi_n=\Lambda_n\phi_n$ normalized in $L^2(0,1)$.
For the fixed-potential response, subtract $a_0$ from the unit-source
solution $a_z$. The difference has zero boundary value and satisfies
$(H_D+z)(a_z-a_0)=-za_0$. Hence, for $z\ne-\Lambda_n$,
\[
a_z=a_0-z(H_D+z)^{-1}a_0
=a_0-z\sum_{n\geq1}\frac{\langle\phi_n,a_0\rangle}{\Lambda_n+z}\phi_n.
\]
Here $a_0$ solves the zero-momentum differential equation with $a_0(0)=1$;
it is not itself in the Dirichlet operator domain.  Green's identity gives
$\Lambda_n\langle\phi_n,a_0\rangle=P(0)\phi_n'(0)\ne0$, since simultaneous
vanishing of $\phi_n(0)$ and $\phi_n'(0)$ would force the mode to vanish.
The boundary-current relation therefore yields
\[
\widehat\Pi_{T,S}^{\mathrm R}(z)
=\frac{\mathcal N_4[P(0)\phi_n'(0)]^2}{z+\Lambda_n}+O(1),
\qquad z\to-\Lambda_n,
\]
where $\widehat\Pi_{T,S}^{\mathrm R}(z)\equiv
\Pi_{T,S}^{\mathrm R}(k^2=\alpha^2z)$.  Local contact terms are analytic
and cannot remove these poles. At a matter pole the photon propagator
vanishes. The nearest pair in the $k$-plane,
$k=\pm i\alpha\sqrt{\Lambda_1}$, gives spatial decay
$e^{-\alpha\sqrt{\Lambda_1}|x|}$ and thus the matter correlation length
in Eq.~\eqref{eq:current-correlation-lengths}.  Photon screening instead
comes from a zero of the full kernel, selected by the mixed boundary
condition above.  We now compare these two spectra variationally.

\paragraph{Two strict lower bounds on length.}
The mixed photon trial space in Eq.~\eqref{eq:screening-Rayleigh}
contains the zero-momentum Dirichlet solution $a_0$. The mixed photon condition follows from
stationarity of the quotient. Using $\mathcal Q[a_0]=\rho_s/\mathcal N_4$
gives
\begin{equation}
t_1<\frac{\rho_s}
{\alpha^2e_R^{-2}+\mathcal N_4\int_0^1a_0^2\,\mathrm du}
=\frac{1}{\alpha^2\lambda_{\mathrm L}^2}.
\label{eq:screening-London-trial}
\end{equation}
Equality would require $a_0$ to obey the interior equation both at $t=0$
and at $t=t_1>0$. For the second comparison, restrict the trial space to
$b(0)=0$. Its minimum is the lowest Dirichlet eigenvalue
$\Lambda_1[V]$. The restriction gives
$t_1<\Lambda_1$: equality would make a zero-boundary ground mode a
photon minimizer and force both its boundary value and derivative to
vanish.  These inequalities prove
$\lambda_{\mathrm{scr}}>\max\{\lambda_{\mathrm L},\ell_S\}$.

\paragraph{Upper bound retaining the boundary photon weight.}
Write an arbitrary trial as $b=c a_0+h$, with $c=b(0)$ and $h(0)=0$.
Since $a_0$ solves $-(Pa_0')'+Va_0=0$ in the interior, integration by parts kills
the cross term, giving
\begin{equation}
\mathcal Q[b]=|c|^2\mathcal Q[a_0]+\mathcal Q[h],
\qquad
\mathcal Q[h]\geq\Lambda_1\|h\|_2^2.
\label{eq:screening-energy-decomposition}
\end{equation}
Set $q_0=\mathcal Q[a_0]>0$, $g=\|a_0\|_2^2>0$ and
$\eta=g/(g+\beta)$, which agrees with
Eq.~\eqref{eq:screening-bulk-fraction}.  Only the bulk norm has a cross
term, since $h(0)=0$.  Cauchy--Schwarz therefore gives
\begin{equation}
\|b\|_\beta^2\leq(g+\beta)|c|^2
+2|c|\sqrt{g\mathcal Q[h]/\Lambda_1}
+\mathcal Q[h]/\Lambda_1.
\label{eq:screening-norm-cross-term}
\end{equation}
Introduce $X=|c|\sqrt{q_0}$, $Y=\sqrt{\mathcal Q[h]}$ and the
dimensionless quantities $A=(g+\beta)/q_0=\alpha^2\lambda_{\mathrm L}^2$,
$B=\Lambda_1^{-1}=\alpha^2\ell_S^2$.  Then
\begin{equation}
\begin{aligned}
\|b\|_\beta^2
&\leq A X^2+2\sqrt{\eta AB}\,XY+B Y^2
\leq\frac{A+B+\sqrt{(A-B)^2+4\eta AB}}{2}(X^2+Y^2)
\\
&=\alpha^2U_\eta\mathcal Q[b],
\qquad t_1\geq\frac1{\alpha^2U_\eta}.
\end{aligned}
\label{eq:screening-variational-upper}
\end{equation}
The second step uses the larger eigenvalue of the symmetric matrix with
diagonal entries $A,B$ and off-diagonal entries $\sqrt{\eta AB}$.
For each nonzero trial, inversion gives
$\mathcal Q[b]/\|b\|_\beta^2\geq1/(\alpha^2 U_\eta)$. Minimizing this
quotient gives the bound on $t_1$ and hence
Eq.~\eqref{eq:screening-refined-upper}; $0<\eta\leq1$ also gives
$U_\eta\leq\lambda_{\mathrm L}^2+\ell_S^2$, completing the original bracket.

\paragraph{Matter scale and thermal bound.}
At $V=0$, the homogeneous Dirichlet spectrum is that of the
transverse Maxwell problem on the fixed Schwarzschild--AdS$_4$ geometry
\cite{Herzog:2007transport}. With metric backreaction a finite-density
background instead gives a coupled problem
\cite{Yin:2016transverse,Yin:2020static}.
Adding $V\geq0$ raises the zero-boundary energy quotient, so
$\Lambda_1[V]\geq\Lambda_1^{(0)}$.  For the reference operator the inverse is
$(H_D[0]^{-1}f)(u)=\int_0^u\mathrm ds\,P(s)^{-1}\int_s^1f(v)\,\mathrm dv$.
Its supremum norm is bounded by the $D=4$ constant in
Eq.~\eqref{eq:appA-Green-majorant},
$\mathfrak C_4=\int_0^1 (1-u)/(1-u^3)\,\mathrm du=\pi/(3\sqrt3)$.
Applying the inverse to the bounded first eigenfunction gives
$1/\Lambda_1^{(0)}\leq\mathfrak C_4$. Thus
$\ell_{N^\ast}^2\leq\mathfrak C_4/\alpha^2=\sqrt3/(16\pi T^2)$, as used
in Eq.~\eqref{eq:screening-spectral-bracket}.

\paragraph{Photon poles and residue.}
The compact Dirichlet realization makes the boundary response
meromorphic. Away from its poles, solve the inhomogeneous Dirichlet
problem with $a(0,z)=1$ to construct the full kernel. Integrating the
equation for $a(u,z)$ against its complex conjugate gives
$\widehat{\mathcal K}_S(z)=\mathcal N_4\mathcal Q[a]
+z[\alpha^2e_R^{-2}+\mathcal N_4\|a\|_2^2]$, pointwise for complex $z$.
Taking imaginary parts yields
\begin{equation}
\frac{\operatorname{Im}\widehat{\mathcal K}_S(z)}{\operatorname{Im}z}
=\alpha^2e_R^{-2}+\mathcal N_4\int_0^1|a(u,z)|^2\,\mathrm du>0.
\label{eq:screening-nonreal-exclusion}
\end{equation}
Thus a zero of the full kernel must be real, and positive energy
requires $z<0$. The mixed ground mode has $0<t_1<\Lambda_1$ and
nonzero boundary amplitude, so $z=-t_1$ is the kernel zero nearest the
origin. At this zero, the unit-source solution is the mixed-boundary
mode normalized to unit boundary value:
\[
a(u,-t_1)=\frac{b_1(u)}{b_1(0)}.
\]
Taking $z\to-t_1$ from the upper half-plane in
Eq.~\eqref{eq:screening-nonreal-exclusion} gives
$\widehat{\mathcal K}_S'(-t_1)>0$ by analyticity there. Converting the
slope from $z$ to $k^2=\alpha^2z$ gives the residue of the propagator,
\begin{equation}
\mathop{\mathrm{Res}}_{k^2=-\alpha^2t_1}\frac{1}{\mathcal K_S(k)}
=\left[e_R^{-2}+\frac{\mathcal N_4}{\alpha^2}
\int_0^1a(u,-t_1)^2\,\mathrm du\right]^{-1}>0.
\label{eq:screening-positive-residue}
\end{equation}
The pole is simple with positive residue, including at $e_R^{-2}=0$.
Fourier inversion of $(k^2+\lambda_{\mathrm{scr}}^{-2})^{-1}$ gives the
line-current field of Eq.~\eqref{eq:screening-line-current}.

\subsection{Numerical controls}
\label{appA:illustration}

Figure~\ref{fig:response-envelope} and Table~\ref{tab:screening-check}
use the same nodeless $D=4$ condensate, with $\psi(1)=1$, $m^2L^2=-2$
and $q=g_F=L=1$.
Writing $y=\psi/u$ removes the leading scalar
falloff.  Adaptive collocation solves the nonlinear scalar and electric
equations with zero scalar source; rescaling fixes $\mathcal J^t=1$, and the
linear critical problem fixes $T_{\mathrm c}$. The finite-wavelength
curve comes from integrating the two unit-source Dirichlet profiles
at real $z$ without imposing the envelope.

Three joint refinements of the background and transverse response use endpoint
cutoffs $2\times10^{-5}$, $10^{-5}$,
$5\times10^{-6}$ and collocation tolerances $10^{-6}$, $5\times10^{-7}$,
$2\times10^{-7}$, with second-order regular horizon data and the leading
omitted endpoint integrals included.  Independent shooting checks the
background density; collocation checks the transverse flux at $z=0,1,9,25$;
the two-profile integral checks the subtraction of fluxes.  At the checked
momenta the response-difference refinement envelope is below
$1.6\times10^{-4}$ relative, the transverse solvers agree within
$2\times10^{-8}$, and the two-profile identity within $4\times10^{-7}$.

The screening lengths of Table~\ref{tab:screening-check} require, in
addition, the photon coupling and two eigenvalue problems.  The photon is
fixed by
$T_{\mathrm c}e_R^{-2}=0.5-3/(4\pi)=0.2612676$ in the same density units.
Shooting locates a zero of the homogeneous mixed-boundary residual, so a pole
of the matter flux cannot be mistaken for a photon zero; boundary-value
collocation checks the eigenvalue.  Chebyshev collocation with polynomial
degrees $32,48,64,96$ checks the mixed photon and homogeneous Dirichlet ground states,
imposing the regular horizon row $3b'(1)+V(1)b(1)=t\,b(1)$; the mixed mode is
nodeless in each calculation.  Under joint refinement the London depth $\lambda_{\mathrm L}$,
the matter length $\ell_S$, the screening length $\lambda_{\mathrm{scr}}$,
and the three upper estimates obtained with $\ell_S$, $\ell_{N^\ast}$
and $\sqrt{\mathfrak C_4}/\alpha$ vary by less than
$8.1\times10^{-6}$ relatively. Shooting and
collocation agree in $t_1$ within $2.6\times10^{-9}$, and full-interval
results differ from cutoff shooting by less than $2.2\times10^{-5}$.  For
$V=0$, refinement changes $\Lambda_1^{(0)}$ by less than $4\times10^{-13}$
relatively, and shooting with cutoff $10^{-7}$ agrees within
$1.8\times10^{-7}$.  

The fourth upper estimate, $\sqrt{U_\eta}$, uses
$\eta=g/(g+\beta)$ from the same zero-mode data and
Eq.~\eqref{eq:screening-refined-upper}; it varies by less than
$1.7\times10^{-6}$ relatively under the same three refinements.
Additional empirical checks of the refined inequality use three condensed
backgrounds and four nonnegative photon weights, together with twenty
constant-potential interval benchmarks.  The quoted numerical discrepancies measure convergence and agreement
between methods. The analytical bounds use the eigenvalues themselves.

For the background in Table~\ref{tab:screening-check},
$\lambda_{\mathrm{scr}}^2-\lambda_{\mathrm L}^2$ is about $22\%$ of
$\ell_S^2$. Using $\ell_{N^\ast}$ in the quadrature bound gives
$\alpha\sqrt{\lambda_{\mathrm L}^2+\ell_{N^\ast}^2}\simeq1.3784$,
which permits a fractional increase of $14.46\%$. Using only the
closed-form thermal bound gives
$\sqrt{\alpha^2\lambda_{\mathrm L}^2+\mathfrak C_4}\simeq1.4334$,
which permits $19.03\%$. On any background covered by
Theorem~\ref{thm:screening-bracket},
Eqs.~\eqref{eq:screening-spectral-bracket} and
\eqref{eq:screening-relative-error-bound} give
$\delta_{\mathrm L}\leq\sqrt{3}/[32\pi(T\lambda_{\mathrm L})^2]$.
Thus $T\lambda_{\mathrm L}\geq1.32$ suffices for a correction below
one percent using the closed-form bound.

%% file: Appendix-B.tex

\section{Counterterm normalization and convention map}
\label{app:renormalization}

The subtraction in Section~\ref{subsec:renormalization} compares two
coefficients of $k^2$, one from the radial matter flux and one from the
boundary Maxwell action. We evaluate them in the same boundary metric
and with the Lorentzian sign convention of Eq.~\eqref{eq:regulated-onshell-functional}.
Their sum gives the finite Maxwell remainder. Appendix~\ref{app:natsuume-okamura}
uses the full photon kernel to compare susceptibility conventions.

\subsection{Finiteness and the common ultraviolet integral}
\label{appB:common-ultraviolet-integral}

The source-free scalar behaves as $\psi=\psi_+u^{(D-1)/2+\nu}+\cdots$, so the
condensate mass $V$ is $O(u^{1+2\nu})$ [Eq.~\eqref{eq:condensate-uv-falloff}].
By Eq.~\eqref{eq:a0-flux-identity}, $-Pa_0'$ tends to
$\int_0^1Va_0\,\mathrm du$, which is finite. Since $P\sim u^{4-D}$,
integrating $a_0'$ from the unit boundary value gives
\begin{equation}
a_0(u)=1+c_0u^{D-3}+o(u^{D-3}),
\qquad
u^{4-D}(1-a_0^2)=O(u),
\label{eq:appB-zero-mode-asymptotics}
\end{equation}
so the omitted interval $0<u<\epsilon$ contributes $O(\epsilon^2)$
to $I_D[a_0]$. The first term of Eq.~\eqref{eq:Maxwell-contact-decomposition}
is therefore the only possible source of a divergence at this order.
Its radial integral is
\begin{equation}
\int_\epsilon^1\!\mathrm du\,u^{4-D}=
\begin{cases}
\dfrac{1-\epsilon^{5-D}}{5-D},&D\neq5,\\[1.2ex]
-\ln\epsilon,&D=5,
\end{cases}
\label{eq:appB-common-ultraviolet-integral}
\end{equation}
It is finite for $D=4$, logarithmic for $D=5$ and a power of the cutoff for
$D>5$, which is the classification in Table~\ref{tab:dimension-map}.

\subsection{Covariant scaling and the response of a local Maxwell term}
\label{appB:covariant-counterterms}

Near the boundary, $\gamma_{ab}\sim(L/z_\epsilon)^2g^{(0)}_{ab}$,
where $z_\epsilon=\epsilon/\alpha$ is the leading Fefferman--Graham
cutoff length. The volume element supplies $(L/z_\epsilon)^{D-1}$,
and the two inverse metrics contracting the field strengths supply
$(z_\epsilon/L)^4$. Thus, to the order needed for the subtraction,
\begin{equation}
\int_{u=\epsilon}\!\mathrm d^{D-1}x\sqrt{-\gamma}\,
\widetilde F_{ab}\widetilde F^{ab}
=L^{D-5}\alpha^{D-5}\epsilon^{5-D}
\int\!\mathrm d^{D-1}x\sqrt{-g^{(0)}}\,
\mathcal F_{ab}\mathcal F^{ab}+\cdots .
\label{eq:appB-cutoff-Maxwell-scaling}
\end{equation}
The relative metric corrections are $O(\epsilon^{D-1})$. At order
$k^2$ the cutoff profile contributes a factor
$a_0(\epsilon)^2=1+O(\epsilon^{D-3})$. Both corrections vanish even
after multiplication by the power divergence for $D>5$ or the logarithm
for $D=5$.

For a static transverse Fourier mode, the field-strength contraction is
$\mathcal F_{ij}(-k)\mathcal F^{ij}(k)=2\mathcal A_i(-k)k^2P_{ij}^T(k)\mathcal A_j(k)$.
A local term $\frac{c}{4}\int\sqrt{-g^{(0)}}\mathcal F_{ab}\mathcal F^{ab}$, divided
by the common time interval $\mathcal T$, therefore contributes
\begin{equation}
\frac{\delta^2W_{\mathrm{loc}}[c]}{\delta\mathcal A_i(-k)\delta\mathcal A_j(k)}
=c\,k^2P_{ij}^T(k)
\label{eq:appB-local-Maxwell-Hessian}
\end{equation}
to the matter response, i.e.\ it shifts $\chi_T\to\chi_T+c$, while the field
energy kernel $-\Pi_T$ receives the opposite shift.  Applied to
Eqs.~\eqref{eq:log-counterterm} and \eqref{eq:power-counterterm} with
Eq.~\eqref{eq:appB-cutoff-Maxwell-scaling}, this gives
Eq.~\eqref{eq:counterterm-gradient-response}, including its signs.

\subsection{Cutoff cancellation and units}
\label{appB:cutoff-cancellation}

Adding the local susceptibility to the common radial contribution
isolates the finite part in each dimension. Inserting Eqs.~\eqref{eq:appB-common-ultraviolet-integral} and
\eqref{eq:counterterm-gradient-response} into
Eq.~\eqref{eq:finite-Maxwell-remainder-definition}, with $x_R=M_R/\alpha$ and
$\mathcal M_5=L/g_F^2$, gives
\begin{equation}
\begin{aligned}
D=4:&\quad\lim_{\epsilon\to0}\bigl[-\mathcal M_4(1-\epsilon)\bigr]=-\mathcal M_4,\\
D=5:&\quad\lim_{\epsilon\to0}\bigl[\mathcal M_5\ln\epsilon-\mathcal M_5\ln(x_R\epsilon)\bigr]
=-\mathcal M_5\ln x_R,\\
D>5:&\quad\lim_{\epsilon\to0}\Bigl[-\mathcal M_D\frac{\epsilon^{5-D}-1}{D-5}
+\frac{\mathcal M_D}{D-5}\epsilon^{5-D}\Bigr]=\frac{\mathcal M_D}{D-5},
\end{aligned}
\label{eq:appB-explicit-cutoff-cancellations}
\end{equation}
which is $\mathcal M_D\mathfrak c_D(x_R)$ of
Eq.~\eqref{eq:reference-scheme-normal-remainder}.  Together with the finite
condensate integral and the optional contact term
[Eq.~\eqref{eq:finite-representative-parameter}], this reproduces
Eq.~\eqref{eq:renormalized-response-three-term-decomposition}.  Only at
$D=5$ does an explicit logarithm of $M_R$ appear at this order; in every
dimension the finite photon coupling must be specified separately at $M_R$
(Section~\ref{subsec:dimensionless-matching}).  Beyond $O(k^2)$, a local
$\mathcal F_{ab}\Box\mathcal F^{ab}$ subtraction is first required at $D\geq7$;
it does not affect the cancellation above
\cite{Bianchi:2001kw,Skenderis:2002wp,Marolf:2006nd}.

On the fixed Schwarzschild--AdS geometry, the transverse equation on
$N^\ast$ depends on the geometric weights $P$ and $w$. Thus $T$ sets the
scale of the Maxwell contribution in
Eq.~\eqref{eq:normal-state-gradient-temperature} even at finite charge
density.  Since the susceptibility has mass dimension $D-5$, its
temperature-dependent part scales as $T^{D-5}=T^{d-4}$ in $d=D-1$
boundary dimensions.  At $d=4$ the power is replaced by a logarithm,
because the subtraction introduces $M_R$.  In each case the coefficient
carries the normalization $L^{D-4}/g_F^2$ of the bulk Maxwell action.
Conformal symmetry alone would not imply density independence in a
general finite-density plasma: dependence on $\mu/T$ is then allowed.

For comparisons at different $D$, the relevant mass dimensions are
\begin{equation}
\begin{aligned}
&[\rho_s]=D-3,
\qquad
[\kappa_m]=[\chi_T^{\mathrm R}]=[e_R^{-2}]=D-5,
\qquad
[\mu_m]=5-D,
\\
&[\lambda_{\mathrm L}]=[\lambda_{\mathrm{scr}}]=[\ell_S]=[\ell_{\mathrm{nl}}]=-1.
\end{aligned}
\label{eq:magnetic-mass-dimensions}
\end{equation}
A comparison across dimensions must specify $M_R$, the dimensionless
photon coupling in Eq.~\eqref{eq:Maxwell-reference-normalization}, the
finite contact convention, the bulk normalizations and any retained
higher-derivative photon coefficients. One can then compare, for example,
$\rho_s/M_R^{D-3}$ and $M_R\lambda_{\mathrm L}$. Changing the photon
coupling changes the depth, while the stiffness is fixed by the matter
background because the photon terms vanish at $k=0$.
Equation~\eqref{eq:phase-difference-exponential-bound} applies separately
to the matched branches at each bulk $D\geq4$. The screening-length
bracket of Theorem~\ref{thm:screening-bracket} is established for the
bulk $D=4$ Maxwell model.

\subsection{Relation to the convention of Ref.~\cite{Natsuume:2022kic}}
\label{app:natsuume-okamura}

Reference~\cite{Natsuume:2022kic} established static Meissner screening
and the permeability contribution from bound currents present without
a condensate in bulk $D=4,5$.  To compare conventions, denote its transverse momentum by $q_{\mathrm N}$ and its boundary
coupling (written $e$ there) by $e_{\mathrm N}$.  Its driven boundary equation
$\nabla_\nu\mathcal F^{\mu\nu}=e_{\mathrm N}^2(\langle\mathcal J^\mu\rangle
+\mathcal J_{\mathrm{ext}}^\mu)$, with
$\langle\mathcal J_y\rangle=[-\rho_s+\chi_T^{\mathrm R}q_{\mathrm N}^2+O(q_{\mathrm N}^4)]\mathcal A_y$,
gives
\begin{equation}
\bigl[\rho_s+\bigl(e_{\mathrm N}^{-2}-\chi_T^{\mathrm R}\bigr)q_{\mathrm N}^2
+O(q_{\mathrm N}^4)\bigr]\mathcal A_y=\mathcal J_{\mathrm{ext}}^y,
\qquad
\kappa_m=e_{\mathrm N}^{-2}-\chi_T^{\mathrm R},
\qquad
\mu_m=\kappa_m^{-1}.
\label{eq:appC-common-kernel}
\end{equation}
Both conventions use the full kernel for driven response and screening.
Our slope $\chi_T^{\mathrm R}$ describes matter at prescribed vector
potential before gauging; it differs from the gauged susceptibility of
Ref.~\cite{Natsuume:2022kic}. For $L=g_F=1$ and $\alpha=r_0$, the
$D=4$ Maxwell remainder in Eq.~\eqref{eq:normal-state-gradient-temperature}
reproduces their uncondensed bound-current term. In $D=5$ the logarithmic
coefficients agree.  Finite subtraction choices are related by the paired shift
\begin{equation}
\chi_{T,2}^{\mathrm R}=\chi_{T,1}^{\mathrm R}+\delta c,
\qquad
e_{R,2}^{-2}=e_{R,1}^{-2}+\delta c,
\qquad
\kappa_{m,2}=\kappa_{m,1},
\label{eq:appC-representative-map}
\end{equation}
which preserves the photon equation and all observables.  In particular,
the matched difference
$\chi_{T,S}^{\mathrm R}-\chi_{T,N^\ast}^{\mathrm R}=\mathcal M_DI_D[a_0]>0$
is invariant.  The BF-saturated $D=5$ example of
Ref.~\cite{Natsuume:2022kic} lies outside our $\nu>0$ domain.  That
reference expands the London coefficients to leading order in the
condensate; our profile integrals and bounds hold at any condensate amplitude.